\documentclass[showpacs,showkeys,preprintnumbers,nofootinbib,amsmath,amssymb,aps,onecolumn,prd,floatfix,11pt]{revtex4-2}
\usepackage{graphicx}
\usepackage{float}
\usepackage{amsmath}
\usepackage{amsfonts}
\usepackage{amssymb}
\usepackage{graphicx}
\usepackage{appendix}
\usepackage{enumerate}
\usepackage{xcolor}
\usepackage{hyperref}
\usepackage{booktabs}
\begin{document}

\title{Integrable Horndeski Cosmological Models:\\ Past-Incompleteness of General Bounce Solutions}

\author{M.A. Kotenko}
 \email{max.kotenko@yandex.ru}
 \affiliation{Physics Faculty,  Lomonosov Moscow State University, \\Leninskie Gory 1-2, 119991 Moscow, Russia}

 \author{S.Yu.~Vernov} 
 \email{svernov@theory.sinp.msu.ru}
\affiliation{Skobeltsyn Institute of Nuclear Physics, Lomonosov Moscow State University, Leninskie Gory 1, 119991, Moscow, Russia}
 \affiliation{Physics Faculty, Lomonosov Moscow State University, Leninskie Gory 1-2, 119991 Moscow, Russia}

\begin{abstract}
{
    We propose a new class of integrable Horndeski cosmological models. From the requirement of scale-covariance, we construct a model with a non-minimally coupled scalar field whose Lagrangian contains three arbitrary functions. In the spatially flat Friedmann universe, the evolution equations are exactly solvable. Using a conformal transformation of the metric, we present integrable Einstein-frame models dual to $k$-/$G$-inflation or power-law inflation. The Lagrangian describing the early contracting phase of the Ageeva--Petrov--Rubakov bounce model belongs to this class of models. We explicitly construct its general solution for the spatially flat Friedmann universe and show that it admits no past-complete non-singular solutions besides the known power-law exact attractor. This demonstrates that past-completeness of a particular attractor solution does not guarantee past-completeness of the general solution. }
\end{abstract}




\maketitle
\newpage
\tableofcontents

\section{Introduction}

The fact that the Universe is isotropic and homogeneous at large scales with high accuracy gives us the possibility to describe the global evolution of the Universe by models with scalar fields. 
There are a lot of cosmological models with scalar fields in their actions, including models with non-minimal coupling. Moreover, $F(R)$ gravity models and models with a scalar-coupled Gauss--Bonnet term can also be included in scalar-tensor theories. All of them are particular cases of the Horndeski framework~\cite{Horndeski:1974wa} (see also~Refs.~\cite{Kobayashi:2011nu,Kobayashi:2019hrl}) which is the most general scalar-tensor theory with second-order field equations.

In pursuit of an extension or an alternative to inflation many researchers use it to build different models to mend the problems that inflation does not solve such as an initial singularity. Horndeski theory by design avoids Ostrogradsky ghosts and allows one to build models in a controllable way. Nonetheless, there are still hurdles and caveats involved in creating a healthy and useful bounce or genesis model. One has to satisfy the observables on scalar power spectrum tilt $n_S$, $r$-ratio, non-gaussianities etc. 

A model satisfying all these conditions often has no obvious way to integrate the Friedmann equations exactly. 
The problem of constructing integrable cosmological models with scalar fields is actively investigated, but their number is not large~\cite{Salopek:1990jq,Chimento:1998ju,Maciejewski:2008hj,Bars:2010zh,Bars:2011mh,Bars:2012mt,Fre:2013vza,Kamenshchik:2013dga,Capozziello:2014ioa,Capozziello:2018gms,Miranda:2024hhe,Boisseau:2015hqa,Kamenshchik:2015cla,Giacomini:2021xsx,Ivanov:2024yjr,Ivanov:2024nnd,Razina:2025jyg}.
Even for minimally coupled scalar field models in the FLRW metric, the equations are integrable only for a few specific forms of the potential.

The most famous integrable cosmological model is the model with a minimally coupled scalar field and an exponential potential. The general solution for this model can be obtained either by solving evolution equations with suitable parametric time~\cite{Fre:2013vza}, or by using the superpotential method based on consideration of the scalar field as an independent variable~\cite{Salopek:1990jq}. In this paper, we use the superpotential method to get the general solution of the Horndeski cosmological model with a non-standard kinetic term.

A method for constructing integrable models with non-minimally coupled scalar fields by using the relation between the Jordan and Einstein frames has been investigated in Refs.~\cite{Kamenshchik:2013dga,Kamenshchik:2015cla,Ivanov:2024yjr,Ivanov:2024nnd}. The integrability of cosmological models with non-minimal coupling can be more apparent than the integrability of the corresponding models in the Einstein frame~\cite{Kamenshchik:2015cla,Ivanov:2024nnd}. In this paper, we also start with a model with non-minimal coupling and construct the Einstein frame integrable models using the conformal transformation of the metric. 

The above-mentioned methods have been applied to get models that can be transformed to  the Einstein frame. To get more complicated integrable Horndeski models that include non-minimal kinetic coupling and the corresponding models with the Gauss--Bonnet term usually   
the strategy based on Noether symmetry methods is used~\cite{Capozziello:1996bi,Capozziello:2012hm,Borowiec:2014wva,Paliathanasis:2014zxa,Dimakis:2017kwx,Capozziello:2014ioa,Capozziello:2018gms,Miranda:2024hhe,Razina:2025jyg}. One imposes a point symmetry on the minisuperspace Lagrangian $L(a,\dot{a},\phi,\dot{\phi})$ to find conserved Noether charges and, thus, to reduce the dynamical systems.

Finally, there is also an approach of autonomous dynamical systems reductions~\cite{Bahamonde:2017ize,Ageeva:2026atr}, which rewrite the Friedmann equations in Hubble-normalized variables to classify fixed points and stability areas. Thus exact general solutions covering the full non-attractor phase space are comparatively rare.

One of the important questions in theoretical cosmology is the evolution of the Universe before inflation.
Single-field integrable cosmological models can be used as main parts for more realistic models of gravity that conform to observational data. The integrable model~\cite{Boisseau:2015hqa} describes a bouncing universe in the framework of scalar-tensor gravity. In this model, the Hubble parameter is a monotonically increasing function. More realistic models with a non-monotonic Hubble parameter can be obtained by slight modifications of this  integrable model~\cite{Boisseau:2016pfh,Pozdeeva:2016cja}.

Since exact general solutions are difficult to obtain, bouncing models are frequently studied through a particular Ansatz~\cite{Ageeva:2022asq,Ageeva:2021yik}. This immediately raises the question of whether general off-attractor solutions preserve the non-singular, past-complete evolution of the Ansatz.

To address this question, we introduce in this paper a general class of scale-covariant $G_2$--$G_4$ Horndeski models containing three arbitrary functions of a scale-invariant kinetic variable, together with logarithmic kinetic couplings constrained by symmetry. As we demonstrate in Section~\ref{sec:new_model}, scale-covariance leaves the equations of motion strictly invariant and reduces the entire spatially flat FLRW system to a quadratic algebraic constraint curve plus one-dimensional quadratures. For purely field-dependent non-minimal coupling $G_4 = G_4(\phi)$, transforming to the Einstein frame produces integrable inflationary models dual to canonical power-law inflation, $k$-inflation, or cubic-Galileon inflation.

An important particular case of our integrable family describes the early contracting phase of the Ageeva--Petrov--Rubakov (APR) no-strong-coupling bounce model~\cite{Ageeva:2022asq,Ageeva:2021yik}. Combining  scale-covariant variables with the superpotential method~\cite{Salopek:1990jq,Arefeva:2004odl,Arefeva:2005mka,Skenderis:2006rr,Vernov:2006dm,Townsend:2007aw,Arefeva:2009tkq,Kamenshchik:2012pw,Vernov:2019ubo,Russo:2023nir}, we obtain the Hubble parameter $H = W(\phi)$ and the full time evolution in the analytic form. We prove that although the power-law ansatz of Ref.~\cite{Ageeva:2022asq} is an asymptotic attractor as $t \to 0^-$, every off-attractor contracting trajectory is unavoidably past-incomplete and originates at a finite birth time $t_*$. In the Einstein frame, this past boundary corresponds to a kination Big Bang singularity with effective equation of state $w_E \to +1$. Away from $t_*$, the contracting branch remains free of ghost and gradient instabilities, and a slight shift of the cubic-Horndeski coupling removes even the mild early-time superluminality present in the base APR model.

The paper is organized as follows. In Section~\ref{sec:new_model}, we introduce the $G_2$--$G_4$ Horndeski action, construct the general scale-covariant class, and prove exact integrability of its spatially flat FLRW Friedmann equations in quadratures. In Section~\ref{sec:nostrong}, we apply this formalism to the APR contracting model: we derive the exact general solution via the superpotential reduction, prove past-incompleteness of all off-attractor trajectories, analyze the phase-space and linear stability properties, and identify the strictly subluminal window in $d_3$. In Section~\ref{subsec:einstein_duality}, we analyze the Einstein-frame duality for $G_4 = G_4(\phi)$. We conclude in Section~\ref{sec:con}. Appendix~\ref{app:asy_APR} details the exact partial-fraction and Appell $F_1$ cosmic-time integration as well as the asymptotic expansions near $t \to 0^-$ and $t \to t_*^+$. Appendix~\ref{app:SR_ein} completes the Einstein-frame conformal transformation and presents the exact slow-roll analysis along the full non-attractor evolution.

\section{New integrable model}
\label{sec:new_model}

\subsection{The Most General Scale-Covariant $G_2$--$G_4$ Model}
\label{subsec:scale_covariant_model}

We consider a subset of the Horndeski models~\cite{Horndeski:1974wa,Kobayashi:2011nu}, described by the following action
\begin{equation}
    S = \int \mathrm{d}^4 x \sqrt{-g}\,\Big(\mathcal{L}_2 + \mathcal{L}_3 + \mathcal{L}_4\Big),
    \label{eq:action_G24}
\end{equation}
where $\phi$ is a dimensionless scalar field and
\begin{align}
    \mathcal{L}_2 &= G_2(\phi, X),  \nonumber \\
    \mathcal{L}_3 & = {}-G_3(\phi, X)\,\Box\phi, \nonumber\\
    \mathcal{L}_4 &= G_4(\phi, X)\,R + G_{4X}\!\left[(\Box\phi)^2 - \nabla_\mu\nabla_\nu\phi\nabla^\mu\nabla^\nu\phi\right], \nonumber\\
    X&={}-\frac{1}{2} g^{\mu\nu}\partial_\mu\phi\, \partial_{\nu}\phi\,,\qquad
\Box \phi = g^{\mu\nu}\nabla_\mu\nabla_\nu\phi. \nonumber
   \end{align}

Here subscripts $\phi$ and $X$ denote partial derivatives with respect to $\phi$ and $X$. The functions $G_2$, $G_3$, and $G_4$ are arbitrary differentiable functions.

We consider a spatially flat FLRW background metric
\begin{equation}
    \mathrm{d}s^2 = -\mathrm{d}t^2 + a^2(t)\,\delta_{ij}\mathrm{d}x^i\mathrm{d}x^j,
    \label{FLRW}
\end{equation}
where $H = \dot{a}/a$ and an overdot denotes differentiation with respect to cosmic time $t$. In this background, the first and second Friedmann equations read~\cite{Kobayashi:2011nu}
\begin{align}
    \mathcal{E} &\equiv 2X G_{2X} - G_2 + 6X\dot{\phi} H G_{3X} - 2X G_{3\phi} - 6H^2 G_4 \nonumber\\
    &\quad + 24 H^2 X\left(G_{4X} + X G_{4XX}\right) - 12 H X\dot{\phi}\, G_{4\phi X} - 6H\dot{\phi}\, G_{4\phi} = 0,
    \label{eq:Friedmann1}\\
    \mathcal{P} &\equiv G_2 - 2X\left(G_{3\phi} + \ddot{\phi}\,G_{3X}\right) + 2\left(3H^2 + 2\dot{H}\right)G_4 - 12 H^2 X G_{4X} - 4H\dot{X} G_{4X} \nonumber\\
    &\quad - 8\dot{H} X G_{4X} - 8 H X\dot{X} G_{4XX} + 2\left(\ddot{\phi} + 2H\dot{\phi}\right)G_{4\phi} + 4X G_{4\phi\phi} + 4X\left(\ddot{\phi} - 2H\dot{\phi}\right)G_{4\phi X} = 0.
    \label{eq:Friedmann2}
\end{align}

Consider the one-parameter global scale transformation acting covariantly on the scalar field and spacetime metric as
\begin{equation}
    \phi \;\longrightarrow\; \phi - \ln\lambda, \qquad
    g_{\mu\nu} \;\longrightarrow\; \lambda^2 g_{\mu\nu} \qquad (\lambda > 0).
    \label{eq:scale_sym}
\end{equation}
On a spatially flat FLRW background, this transformation corresponds to $t \to \lambda t$, $H \to \lambda^{-1} H$, $\dot{\phi} \to \lambda^{-1}\dot{\phi}$, $e^\phi \to \lambda^{-1}e^\phi$, and $X \to \lambda^{-2} X$. Thus the dimensionless kinetic combination
\begin{equation}
    Z \;\equiv\; \frac{X e^{-2\phi}}{M_{\mathrm{Pl}}^2}
    \label{eq:Z_def}
\end{equation}
is strictly invariant under~\eqref{eq:scale_sym}, while $\sqrt{-g} \to \lambda^4\sqrt{-g}$, $R \to \lambda^{-2}R$, and $\Box\phi \to \lambda^{-2}\Box\phi$. Any action whose Lagrangian transforms this way up to a total divergence,
\begin{equation}
    \mathcal{L} \;\longrightarrow\; \lambda^{-2\mu-2}\mathcal{L} + \nabla_\mu J^\mu
    \quad\Longrightarrow\quad
    S = \int \mathrm{d}^4 x\sqrt{-g}\,\mathcal{L} \;\longrightarrow\; \lambda^{-2\mu+2} S,
    \label{eq:scale_cov}
\end{equation}
leaves all equations of motion strictly invariant under~\eqref{eq:scale_sym}.

By direct power counting we then construct the most general representation of Lagrangian coefficients obeying this symmetry.  $G_2$, $G_3$, and $G_4$ must respectively carry powers $e^{2(\mu+1)\phi}$, $e^{2\mu\phi}$, and $e^{2\mu\phi}$ multiplied by arbitrary functions of $Z$. This scale covariance also allows for logarithmic kinetic couplings of the form appearing in Horndeski bounce models:
\begin{align}
    G_2(\phi, X) &= \hat{g}\,M_{\mathrm{Pl}}^4\,e^{2(\mu+1)\phi} f_2(Z) + k(\phi)\,X\ln\!\left(\frac{X}{M_{\mathrm{Pl}}^2}\right), \label{eq:G2_gen}\\
    G_3(\phi, X) &= \hat{g}\,M_{\mathrm{Pl}}^2\,e^{2\mu\phi} f_3(Z) + h(\phi)\ln\!\left(\frac{X}{M_{\mathrm{Pl}}^2}\right), \label{eq:G3_gen}\\
    G_4(\phi, X) &= \frac{\hat{g}\,M_{\mathrm{Pl}}^2}{2}\,e^{2\mu\phi} f_4(Z), \label{eq:G4_gen}
\end{align}
where $f_2(Z)$, $f_3(Z)$, and $f_4(Z)$ are arbitrary functions and $h(\phi) = h_0\,M_{\mathrm{Pl}}^2 e^{2\mu\phi}$. 

Under~\eqref{eq:scale_sym}, the logarithm shifts as $\ln(X/M_{\mathrm{Pl}}^2) \to \ln(X/M_{\mathrm{Pl}}^2) - 2\ln\lambda$, so the logarithmic pair $\mathcal{L}_{\ln} = k(\phi)X\ln(X/M_{\mathrm{Pl}}^2) - h(\phi)\ln(X/M_{\mathrm{Pl}}^2)\Box\phi$ gives
\begin{equation}
    \Delta\mathcal{L}_{\ln} = 2(\ln\lambda)\,\lambda^{-2\mu-2}\!\left[-k(\phi)X + h(\phi)\Box\phi\right].
    \label{eq:delta_L_ln}
\end{equation}
Integrating $h(\phi)\Box\phi$ by parts, where $g^{\mu\nu}\partial_\mu\phi\,\partial_\nu\phi = -2X$, gives the identity
\begin{equation}
    \sqrt{-g}\,h(\phi)\Box\phi = \partial_\mu\!\left(\sqrt{-g}\,h(\phi)\nabla^\mu\phi\right) + 2\sqrt{-g}\,h'(\phi)X.
    \label{eq:ibp_box}
\end{equation}
Therefore $\Delta\mathcal{L}_{\ln}$ reduces to a pure boundary term $\nabla_\mu J^\mu$ if  $k(\phi)$ and $h(\phi)$ satisfy the exact shift-cancellation condition
\begin{equation}
    k(\phi) = 2 h'(\phi) = 4\mu h_0\,M_{\mathrm{Pl}}^2 e^{2\mu\phi}.
    \label{eq:shift_cancel}
\end{equation}

Parameterizing $h_0 = \frac{\hat{g}}{2}(d_3 + 2\mu)$ in terms of a dimensionless constant $d_3$ fixes 
\begin{equation*}
    k(\phi) = 2\mu\hat{g}\,M_{\mathrm{Pl}}^2(d_3 + 2\mu)e^{2\mu\phi},
\end{equation*} 
reproducing the exact $X\ln X$ coefficient of the APR model~\cite{Ageeva:2022asq} directly from symmetry.\footnote{We retain the overall dimensionless coupling $\hat{g}$ explicitly rather than absorbing it into a constant shift of $\phi$: at $\mu = 1$, the physical perturbation coupling $\hat{g}_{\mathrm{eff}} \equiv \hat{g}e^{2(\mu-1)\phi_0}$ is independent of $\phi_0$ so $\hat{g}$ cannot be removed, while for $\mu - 1 \sim 10^{-2}$ and $\hat{g} \sim 10^8$--$10^9$, absorbing $\hat{g}$ into $\phi_0$ would require $\phi_0 \sim 10^3$ ($e^{-\phi_0}\sim 10^{-434}$).}

\subsection{Solving Friedmann Equations}
\label{subsec:integrability_proof}

Because the field equations are invariant under~\eqref{eq:scale_sym}, it is convenient to write them in terms of new scale-invariant parameters. We introduce
\begin{equation}
    x \equiv \frac{M_{\mathrm{Pl}} e^\phi}{H}, \qquad
    y \equiv \frac{\dot{\phi}}{M_{\mathrm{Pl}} e^\phi}, \qquad
    \epsilon_H \equiv -  \frac{\dot{H}}{H^2}, \qquad
    q \equiv \frac{\ddot{\phi}}{H^2},
    \label{eq:xy_vars}
\end{equation}
so that $\dot{\phi} = x y H$ and $Z = y^2/2$. 

Substituting~\eqref{eq:G2_gen}--\eqref{eq:G4_gen}  into the first Friedmann equation~\eqref{eq:Friedmann1} and dividing by $\hat{g}M_{\mathrm{Pl}}^2 e^{2\mu\phi}H^2$, we get that all factors of $e^\phi$, $H$, and $\ln(X/M_{\mathrm{Pl}}^2)$ cancel identically. What remains is a purely algebraic constraint curve $P(x,y) = 0$ that is quadratic in $x$:
\begin{equation}
    P(x,y) \equiv A_0(y) + A_1(y)\,x + A_2(y)\,x^2 = 0,
    \label{eq:Pxy_quad}
\end{equation}
with coefficients 
\begin{align}
    A_0(y) &= -3 f_4 + 3 y^2\!\left(2 f_{4,Z} + y^2 f_{4,ZZ}\right), \label{eq:A0}\\
    A_1(y) &= 3 y\!\left[d_3 + 2\mu - 2\mu f_4 + y^2 f_{3,Z} + (3 - 2\mu)y^2 f_{4,Z} + y^4 f_{4,ZZ}\right], \label{eq:A1}\\
    A_2(y) &= -f_2 + y^2\!\left[2\mu(d_3 + 2\mu) - 2\mu f_3 + f_{2,Z} + y^2 f_{3,Z}\right], \label{eq:A2}
\end{align}
where derivatives are taken with respect to $Z$. Because~\eqref{eq:Pxy_quad} is quadratic in $x$, the constraint $x = x_\pm(y)$ is always solvable in closed form by elementary square roots for arbitrary $f_2(Z), f_3(Z), f_4(Z)$. Moreover, whenever $A_0, A_1, A_2$ are at most linear in $y$, like in the APR model, $y = y(x)$ is purely rational.\footnote{If one shifts $f_3(Z) \to f_3(Z) + (d_3+2\mu)$ so that the logarithmic term in $G_3$ takes the APR form $\frac{1}{2}\hat{g}\,M_{\mathrm{Pl}}^2 e^{2\mu\phi}(d_3+2\mu)[2 + \ln(X/M_{\mathrm{Pl}}^2)]$, the $+2\mu(d_3+2\mu)y^2$ piece in $A_2(y)$ cancels identically.}

Substituting~\eqref{eq:G2_gen}--\eqref{eq:G4_gen} into the second Friedmann equation~\eqref{eq:Friedmann2} and dividing by $\hat{g}\,M_{\mathrm{Pl}}^2 e^{2\mu\phi}H^2$ in a similar manner leaves us with a relation linear in $(\epsilon_H,q)$:
\begin{equation}
    Q(x,y,\epsilon_H,q) \equiv Q_0(x,y) - Q_{\epsilon_H}(y)\,\epsilon_H + Q_q(x,y)\,q = 0,
    \label{eq:Qxyhq}
\end{equation}
where
\begin{align}
    Q_0(x,y) &= 3 f_4 - 3 y^2 f_{4,Z} + x\!\left[4\mu y f_4 + 2(1 - 2\mu)y^3 f_{4,Z} + 2 y^5 f_{4,ZZ}\right] \nonumber\\
    &\quad + x^2\!\left[f_2 + 2\mu y^2(2\mu f_4 - f_3) + y^4\!\left(f_{3,Z} + 2(1 - 2\mu)f_{4,Z}\right) + y^6 f_{4,ZZ}\right], \label{eq:Q0_exp}\\
     Q_{\epsilon_H}(y) &= 2\!\left(f_4 - y^2 f_{4,Z}\right), \label{eq:Qh_exp}\\
    Q_q(x,y) &= -(d_3 + 2\mu) + 2\mu f_4 - y^2 f_{3,Z} - \frac{2y}{x}f_{4,Z} + (2\mu - 3)y^2 f_{4,Z} - \frac{y^3(2 + x y)}{x}f_{4,ZZ}. \label{eq:Qq_exp}
\end{align}
Using $\dot{H} = -\epsilon_H H^2$, $\ddot{\phi} = q H^2$, and $\dot{\phi} = x y H$ from~\eqref{eq:xy_vars}, the cosmic time derivatives of $(x,y)$ are
\begin{equation}
    \dot{x} = H\!\left(x^2 y + x \epsilon_H\right), \qquad
    \dot{y} = H\!\left(\frac{q}{x} - x y^2\right).
    \label{eq:xdot_ydot_gen}
\end{equation}
Differentiating the constraint $P(x,y) = 0$ with respect to $t$ gives us a second linear equation for $(\epsilon_H,q)$,
\begin{equation}
    \frac{\dot{P}}{H} = P_x\!\left(x^2 y + x\epsilon_H\right) + P_y\!\left(\frac{q}{x} - x y^2\right) = 0.
    \label{eq:Pdot}
\end{equation}

Whenever the determinant $\Delta(x,y) \equiv x P_x Q_q + x^{-1} P_y Q_{\epsilon_H} \neq 0$, the linear system~\eqref{eq:Qxyhq}--\eqref{eq:Pdot} solves uniquely for $\epsilon_H(x,y)$ and $q(x,y)$:
\begin{align}
    \epsilon_H(x,y) &= -\frac{x y(x P_x - y P_y)Q_q - x^{-1} P_y Q_0}{\Delta(x,y)}, \label{eq:epsH_sol}\\
    q(x,y) &= \frac{x y(y P_y - x P_x)Q_{\epsilon_H} - x P_x Q_0}{\Delta(x,y)}. \label{eq:hq_sol}
\end{align}
On the constraint surface $P(x,y) = 0$, the determinant satisfies the exact identity
\begin{equation*}
    \Delta(x,y) = \frac{4\Theta^2\mathcal{G}_S}{\left(\hat{g}\,M_{\mathrm{Pl}}^2 e^{2\mu\phi}\right)^2 H^2 x y\,\mathcal{G}_T},
\end{equation*}
where $\Theta$, $\mathcal{G}_S$, and $\mathcal{G}_T$ are the quadratic perturbation coefficients defined in Section~\ref{subsec:global_stab}, Eqs.~\eqref{eq:GS_FS_def}--\eqref{eq:Theta_def}. The algebraic non-degeneracy condition $\Delta \neq 0$ therefore coincides directly with $\mathcal{G}_S \neq 0$ for $\Theta \neq 0$.

Inserting an algebraic branch $x = x_\pm(y)$ of~\eqref{eq:Pxy_quad} into the ratio $\mathrm{d}y/\mathrm{d}\phi = \dot{y}/\dot{\phi}$ produces a separable first-order equation,
\begin{equation}
    \frac{\mathrm{d}y}{\mathrm{d}\phi} = \frac{q(x_\pm(y),y)/x_\pm(y) - x_\pm(y) y^2}{x_\pm(y) y} \equiv G(y),
    \label{eq:dy_dphi_gen}
\end{equation}
which allows us to get the exact solutions in quadratures
\begin{align}
    &\phi(y) - \phi_0 = \int \frac{\mathrm{d}y}{G(y)}, \qquad
    H(y) = \frac{M_{\mathrm{Pl}} e^{\phi(y)}}{x_\pm(y)}, \\
    &\ln\!\frac{a(y)}{a_0} = \int \frac{\mathrm{d}y}{x_\pm(y)\,y\,G(y)},\qquad
    t(y) - t_0 = \int \frac{e^{-\phi(y)}\,\mathrm{d}y}{M_{\mathrm{Pl}}\,y\,G(y)}.
    \label{eq:general_quadratures}
\end{align}
Equivalently, when $P(x,y) = 0$ is solved for $y = y(x)$, the quadratures are parameterized by $x$ with $\mathrm{d}\phi/\mathrm{d}x = y/(x y+ \epsilon_H)$.

\section{Ageeva--Petrov--Rubakov model and its general solution}
\label{sec:nostrong}

The early contracting phase of the Ageeva--Petrov--Rubakov (APR) cosmological bounce model~\cite{Ageeva:2022asq,Ageeva:2021yik,Ageeva:2024qbp,Ageeva:2026atr} is a particular case of the scale-covariant integrable class~\eqref{eq:G2_gen}--\eqref{eq:G4_gen} with
\begin{equation}
    f_4(Z) = 1, \qquad f_3(Z) = d_3 + 2\mu, \qquad f_2(Z) = c_2 - \kappa\sqrt{2Z}.
    \label{eq:apr_choice}
\end{equation}
Originally, this model was constructed to evade the Horndeski no-go theorem~\cite{Libanov:2016kfc,Kobayashi:2016xpl}, which states that under reasonable conditions of $a(t) > 0$ and smoothness of the Lagrangian functions around a spatially flat FLRW background, extending a non-singular cosmology over the full time interval $-\infty < t < +\infty$ inevitably leads to ghost or gradient instabilities whenever both integrals
\begin{equation}
    \int_{-\infty}^{t} a(t')\left(\mathcal{F}_T + \mathcal{F}_S\right)\mathrm{d}t' = \infty,
    \qquad
    \int_{t}^{+\infty} a(t')\left(\mathcal{F}_T + \mathcal{F}_S\right)\mathrm{d}t' = \infty
    \label{eq:nogo}
\end{equation}
diverge, where $\mathcal{F}_S$ and $\mathcal{F}_T$ are the time-dependent gradient coefficients in the quadratic perturbation actions~\eqref{eq:S2_actions} for scalar and tensor modes, respectively. By choosing the Lagrangian coefficients so that $\mathcal{G}_T = \mathcal{F}_T \propto e^{2\mu\phi} \to 0$ sufficiently fast in the asymptotic past $t \to -\infty$, the APR construction makes the past integral in~\eqref{eq:nogo} converge while keeping the power-law contracting background in a weakly coupled regime~\cite{Ageeva:2021yik,Ageeva:2022asq}.

Let us now analyze the integrability and full phase space of this model in detail. Substituting~\eqref{eq:apr_choice} with $h_0 = \frac{\hat{g}}{2}(d_3 + 2\mu)$ into~\eqref{eq:G2_gen}--\eqref{eq:G4_gen} yields the cubic Horndeski functions
\begin{equation}
\label{Gi}
\begin{split}
    G_2(\phi, X) &= M_{\mathrm{Pl}}^4\hat{g}\,e^{2\mu\phi}\left\{
        e^{\phi}\left[c_2\,e^{\phi} - \frac{\kappa}{M_{\mathrm{Pl}}}\sqrt{2X}\right]
        + 2\,\frac{\mu(d_3 + 2\mu)}{M_{\mathrm{Pl}}^2}\,X\ln\!\left(\frac{X}{M_{\mathrm{Pl}}^2}\right)
    \right\}, \\
    G_3(\phi, X) &= \frac{M_{\mathrm{Pl}}^2}{2}\,\hat{g}(d_3 + 2\mu)\,e^{2\mu\phi}
        \left[2 + \ln\!\left(\frac{X}{M_{\mathrm{Pl}}^2}\right)\right], \\
    G_4(\phi) &= \frac{M_{\mathrm{Pl}}^2}{2}\,\hat{g}\,e^{2\mu\phi},
\end{split}
\end{equation}
where $M_{\mathrm{Pl}}$ is the reduced Planck mass, $\phi$ is dimensionless, and $\hat{g}$, $\mu$, $\kappa$, $c_2$, $d_3$ are dimensionless constants.

Substituting~\eqref{Gi} into the Friedmann equations~\eqref{eq:Friedmann1}--\eqref{eq:Friedmann2} on the branch $\dot{\phi} > 0$ (so that $\sqrt{2X} = \dot{\phi}$) gives
\begin{align}
    3 d_3 H\dot{\phi} = 3H^2 + M_{\mathrm{Pl}}^2 c_2\,\mathrm{e}^{2\phi},& \label{eq:apr_F1}\\
    2\dot{H} - d_3\ddot{\phi} + 3H^2 + 4\mu H\dot{\phi} + M_{\mathrm{Pl}}^2 c_2\,\mathrm{e}^{2\phi} - M_{\mathrm{Pl}}\kappa\dot{\phi}\,e^{\phi} - 2\mu d_3\dot{\phi}^2 = 0&. \label{eq:apr_F2}
\end{align}
For $c_2 > 0$ and $d_3 < 0$, Eq.~\eqref{eq:apr_F1} immediately implies $H\dot{\phi} < 0$, and hence $H \neq 0$ and $\dot{\phi} \neq 0$ ($X \neq 0$) everywhere along physical trajectories.

Differentiating~\eqref{eq:apr_F1} with respect to cosmic time $t$ yields
\begin{equation}
    \label{equd2phi}
    \ddot{\phi} = \frac{1}{9 d_3^2 H^2}\left[
        6 M_{\mathrm{Pl}}^2 c_2 H^2\,\mathrm{e}^{2\phi}
        + 2 M_{\mathrm{Pl}}^4 c_2^2\,\mathrm{e}^{4\phi}
        + 9 d_3 \dot{H} H^2
        - 3 M_{\mathrm{Pl}}^2 c_2 d_3 \dot{H}\,\mathrm{e}^{2\phi}
    \right].
\end{equation}
Eliminating $\dot{\phi}$ and $\ddot{\phi}$ from~\eqref{eq:apr_F2} via~\eqref{eq:apr_F1} and~\eqref{equd2phi} gives the explicit first-order dynamical system
\begin{equation}
\label{system1}
\begin{split}
    \dot{H} &= \frac{1}{3 d_3}\left[2 M_{\mathrm{Pl}}^2 c_2(\mu + 1)\,\mathrm{e}^{2\phi} + 3 M_{\mathrm{Pl}}\kappa H\,e^{\phi} - 3(2\mu + 3 d_3)H^2\right], \\
    \dot{\phi} &= \frac{1}{3 d_3 H}\left(3 H^2 + M_{\mathrm{Pl}}^2 c_2\,\mathrm{e}^{2\phi}\right).
\end{split}
\end{equation}

One particular power-law solution of~\eqref{system1} is known~\cite{Ageeva:2022asq}:
\begin{equation}
    \label{exactsolution}
    \phi = -\ln(\mathcal{A} M_{\mathrm{Pl}} t), \qquad H = \frac{C}{t},
\end{equation}
where $\dot{\phi} = -1/t > 0$ requires $t < 0$ and $\mathcal{A} < 0$ (so that $\mathcal{A} M_{\mathrm{Pl}} t > 0$). Substituting~\eqref{exactsolution} into~\eqref{eq:apr_F1} relates $\mathcal{A}$ and $C$ as
\begin{equation}
    \mathcal{A} = \pm\frac{\sqrt{-3 C c_2(C + d_3)}}{3 C(C + d_3)},
    \label{eq:A_of_C}
\end{equation}
where the upper sign gives $\mathcal{A} < 0$ for $C > 0$, $C + d_3 < 0$, and $c_2 > 0$. Substituting~\eqref{exactsolution} and~\eqref{eq:A_of_C} into~\eqref{system1} gives the algebraic condition on $C$:
\begin{equation}
    \label{equC}
    6 C(C + d_3)\mu + 6 C(C + d_3)
    \mp \frac{9 C^2(C + d_3)\kappa}{\sqrt{-3 C(C + d_3) c_2}}
    + 9 C^2 d_3 + 6 C^2\mu - 3 C d_3 = 0.
\end{equation}
If the model parameters are not fixed in advance, one may choose $C$ freely and express $c_2$ and $\kappa$ via~\eqref{eq:A_of_C}--\eqref{equC}. In particular, setting $C = \chi \in (0,1)$ and normalizing the constant shift of $\phi$ so that $\mathcal{A} = -1$ (i.e.\ $e^{\phi} = (-M_{\mathrm{Pl}} t)^{-1}$ on $t < 0$) uniquely fixes $c_2$ and $\kappa$ to
\begin{equation}
    c_2 = -3\chi(\chi + d_3), \qquad \kappa = -d_3(1 + 2\mu) - \chi(2 + 3d_3 + 4\mu).
    \label{eq:c2_kappa_gen}
\end{equation}
In the base APR model, one sets $d_3 = -2$ to obtain a small scalar sound speed. Introducing $s \equiv \chi(2 - \chi) > 0$, Eq.~\eqref{eq:c2_kappa_gen} simplifies to
\begin{equation}
    c_2 = 3s = 3\chi(2 - \chi), \qquad \kappa = 2 + 4\chi + 4\mu(1 - \chi).
    \label{eq:c2_kappa_base}
\end{equation}
On this power-law background, Ref.~\cite{Ageeva:2022asq} showed that scalar and tensor perturbations share the Hankel index $\nu_S = \nu_T \equiv \nu = \frac{1 + 2\mu - 3\chi}{2(1-\chi)}$, yielding the spectral tilt $n_S - 1 = 2(1-\mu)/(1-\chi)$ and constant scalar sound speed squared $u_S^2 = \frac{2}{3}(1-\chi)(\mu-1)$.

\subsection{Superpotential reduction and exact general solution}
\label{subsec:superpot}

To find the general solution of~\eqref{system1}, we apply the superpotential method~\cite{Salopek:1990jq,Vernov:2019ubo} by treating the Hubble parameter as a function of the scalar field, $H = W(\phi)$. Dividing the two equations in~\eqref{system1} gives
\begin{equation}
    W_{,\phi} = \frac{\dot{H}}{\dot{\phi}} = \frac{H\left[2 M_{\mathrm{Pl}}^2 c_2(\mu + 1)\,\mathrm{e}^{2\phi} + H\left(3 M_{\mathrm{Pl}}\kappa\,e^{\phi} - 3(3d_3 + 2\mu)H\right)\right]}{M_{\mathrm{Pl}}^2 c_2\,\mathrm{e}^{2\phi} + 3H^2}.
    \label{eq:Wphi}
\end{equation}
In terms of the dimensionless scale-invariant variable $x \equiv M_{\mathrm{Pl}}\,e^{\phi}/H$ introduced in~\eqref{eq:xy_vars}, this becomes
\begin{equation}
    W_{,\phi} = \frac{2 c_2(\mu + 1)x^2 + 3\kappa x - 9d_3 - 6\mu}{x(c_2 x^2 + 3)}\,M_{\mathrm{Pl}}\,e^{\phi}.
\end{equation}
Since $x_{,\phi} = x - (x^2 / M_{\mathrm{Pl}}\,e^{\phi})W_{,\phi}$, the superpotential equation reduces directly to a separable first-order autonomous differential equation for $x(\phi)$:
\begin{equation}
    \label{eq:dx_apr}
    \frac{\mathrm{d}x}{\mathrm{d}\phi} = {} -\frac{x\!\left[c_2(2\mu+1)x^2 + 3\kappa x - 9d_3 - 6\mu - 3\right]}{c_2 x^2 + 3} \equiv f_x(x).
\end{equation}
Equivalently, Eq.~\eqref{eq:dx_apr} follows directly from the general scale-covariant quadrature formula~\eqref{eq:general_quadratures} applied to~\eqref{eq:apr_choice}, where the algebraic Friedmann constraint~\eqref{eq:apr_F1} is linear in $y \equiv \dot{\phi}/(M_{\mathrm{Pl}}e^{\phi})$:
\begin{equation}
    y(x) = \frac{c_2 x^2 + 3}{3 d_3 x}.
    \label{eq:y_apr}
\end{equation}
Thus the superpotential $W(\phi) = M_{\mathrm{Pl}}\,\mathrm{e}^{\phi(x)}/x$ is determined in exact parametric form once~\eqref{eq:dx_apr} is integrated.

For convenience in comparing with previous studies~\cite{Ageeva:2022asq,Ageeva:2024qbp,Ageeva:2026atr}, we set $M_{\mathrm{Pl}} = 1$ from this point onward unless stated otherwise. For the base APR parameters~\eqref{eq:c2_kappa_base} ($d_3 = -2$), the quadratic polynomial in the numerator of~\eqref{eq:dx_apr} factors into two negative roots,
\begin{align}
    x_2 &= -\frac{1}{\chi}, & y_2 &= y(x_2) = 1, \label{eq:x2}\\
    x_3 &= -\frac{5 - 2\mu}{(2\mu + 1)(2 - \chi)}, & y_3 &= y(x_3) = \frac{(2\mu + 1)^2 - 12\chi(\mu - 1)}{5 + 8\mu - 4\mu^2},
    \label{eq:x2_x3}
\end{align}
which satisfy $x_2 < x_3 < 0$ throughout the physical parameter space $0 < \chi < 1$, $1 \le \mu < 5/2$, and $2\mu + 1 - 3\chi > 0$~\cite{Ageeva:2022asq}. Multiplying~\eqref{eq:dx_apr} by $\dot{\phi} = e^{\phi}y(x) = -e^{\phi}(c_2 x^2 + 3)/(6x)$ cancels the factor $c_2 x^2 + 3$ identically and yields
\begin{equation}
    \dot{x} = \frac{1}{P}\,\mathrm{e}^{\phi(x)}(x - x_2)(x - x_3), \qquad P \equiv \frac{2}{s(2\mu + 1)} > 0.
    \label{eq:xdot_apr}
\end{equation}
On the contracting branch ($H < 0$, $\dot{\phi} > 0$, hence $x < 0$), every trajectory with $x < x_2$ obeys $\dot{x} > 0$ strictly, so $x(t)$ increases monotonically from $-\infty$ toward $x_2$.

Integrating $\mathrm{d}\phi/\mathrm{d}x = 1/f_x(x)$ and $\mathrm{d}\ln a/\mathrm{d}x = H/\dot{x}$ by partial fractions (see Appendix~\ref{app:asy_APR} for the explicit derivation) yields the exact general solution in parametric form:
\begin{equation}
    \mathrm{e}^{\phi(x) - \phi_0} = |x|^{\alpha_1}\,|x - x_2|^{-\alpha_2}\,|x - x_3|^{-\alpha_3}, \qquad
    H(x) = \frac{\mathrm{e}^{\phi(x)}}{x}, \qquad
    a(x) = a_0\,|x|^{\beta_1}\,|x - x_2|^{\beta_2}\,|x - x_3|^{\beta_3},
    \label{eq:exact_profiles}
\end{equation}
with exponents
\begin{align}
    \alpha_1 &= \frac{1}{2\mu - 5}, &
    \alpha_2 &= \frac{1}{2\mu + 1 - 3\chi}, &
    \alpha_3 &= \frac{12\chi(\mu-1) - (2\mu+1)^2}{(2\mu+1-3\chi)(5 + 8\mu - 4\mu^2)}, \label{eq:alphas}\\
    \beta_1 &= \frac{2}{5 - 2\mu}, &
    \beta_2 &= \frac{\chi}{2\mu + 1 - 3\chi}, &
    \beta_3 &= -\frac{(2-\chi)(2\mu+1)}{(5-2\mu)(2\mu+1-3\chi)}. \label{eq:betas}
\end{align}
Regardless of $\chi$ (and in fact for arbitrary $d_3$, as noted in Section~\ref{subsec:alphamodel}), these exponents satisfy the exact algebraic identities
\begin{equation}
    \alpha_1 - \alpha_2 - \alpha_3 = -\frac{1}{2\mu + 1}, \qquad
    p \equiv 1 + \alpha_1 - \alpha_2 - \alpha_3 = \frac{2\mu}{2\mu+1} > 0, \qquad
    \beta_1 + \beta_2 + \beta_3 = 0.
    \label{eq:exp_ids}
\end{equation}

Because $p > 0$, fixing the time origin $t = 0$ at $x = x_2$ allows the cosmic-time integral $\mathrm{d}t = \mathrm{d}x/\dot{x}$ to be evaluated in closed form in terms of the Appell $F_1$ hypergeometric function (see Appendix~\ref{app:asy_APR}), and its limit $x \to -\infty$ converges absolutely. Every non-attractor contracting solution is therefore past-incomplete, originating at the finite birth time
\begin{equation}
    t_* = -P\,\mathrm{e}^{-\phi_0}\,|x_2|^{-p}\,B(\alpha_2, p)\,{}_2F_1\!\left(1-\alpha_3,\,p;\,\alpha_2+p;\,\frac{x_3}{x_2}\right) < 0,
    \label{eq:tstar_main}
\end{equation}
where $B(\alpha_2, p) = \Gamma(\alpha_2)\Gamma(p)/\Gamma(\alpha_2+p)$. For our numerical benchmark we choose $\chi = 0.4$ and $\mu = 1.0099$ (with $\phi_0 = 0$), which fixes $n_S = 1 + 2(1-\mu)/(1-\chi) = 0.967$ to the Planck 2018 central value~\cite{Planck:2018jri}. For this benchmark point, Eq.~\eqref{eq:tstar_main} gives $t_* = -1.7109$.

Near $t_*$ ($\Delta t \equiv t - t_* \to 0^+$), the Jordan-frame scale factor approaches a finite constant $a \to a_0$ while $H \propto -(\Delta t)^{1+1/\mu} \to 0^-$ and $\dot{H} \propto -(\Delta t)^{1/\mu} \to 0^-$. Yet the scalar field and effective gravitational coupling behave singularly, with $e^{\phi} \propto (\Delta t)^{1/(2\mu)} \to 0$, $\dot{\phi} \propto (\Delta t)^{-1} \to +\infty$, and $M_{\mathrm{Pl,eff}}^2  \propto \Delta t \to 0$. Transforming to the Einstein frame of Section~\ref{subsec:einstein_duality} clarifies the physical nature of this boundary: since $\mathrm{d}\tilde{t} = \sqrt{\hat{g}}\,\mathrm{e}^{\mu\phi}\mathrm{d}t \propto (\Delta t)^{1/2}\mathrm{d}(\Delta t)$ implies $\Delta\tilde{t} \propto (\Delta t)^{3/2}$, the Einstein-frame scale factor and Hubble rate behave as
\begin{equation}
    \tilde{a} \propto (\Delta t)^{1/2} \propto (\Delta\tilde{t})^{1/3}, \qquad
    \tilde{H} \propto (\Delta t)^{-3/2} \propto (\Delta\tilde{t})^{-1}, \qquad \text{as }\Delta\tilde{t} \to 0^+.
    \label{eq:kination_bb}
\end{equation}
The finite birth time $t_*$ is thus an Einstein-frame kination Big Bang singularity. As $t \to 0^-$ ($\tilde{t} \to +\infty$), the Einstein-frame background relaxes smoothly from kination ($w_E = +1$) to power-law inflation $\tilde{H}(\tilde{t}) = \frac{\mu - \chi}{(\mu - 1)\tilde{t}}$, as shown explicitly in Appendix~\ref{app:SR_ein} (see Fig.~\ref{fig:jordan_vs_einstein}).

\begin{figure}[htbp]
    \centering
    \includegraphics[width=0.94\textwidth]{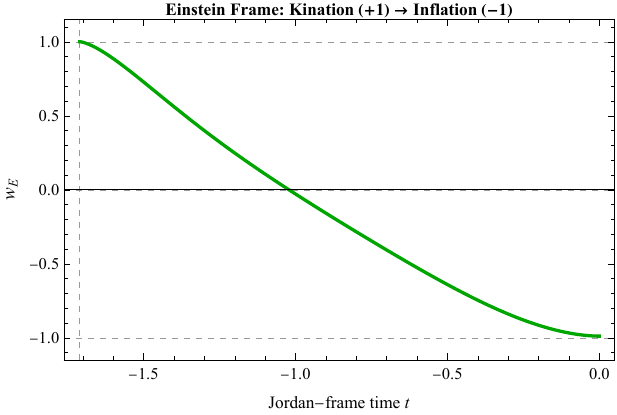}
    \caption{Einstein-frame effective equation of state $w_E(t) = -1 - \frac{2\,\mathrm{d}\tilde{H}/\mathrm{d}\tilde{t}}{3\tilde{H}^2}$ rolling smoothly from kination ($w_E = +1$) at $t_*$ to power-law inflation ($w_E \approx -0.99$) as $t \to 0^-$, for $\chi = 0.4$, $\mu = 1.0099$.}
    \label{fig:jordan_vs_einstein}
\end{figure}

\subsection{Phase-space geometry and Lyapunov stability}
\label{subsec:ph-space}

To analyze the global phase portrait and stability of the fixed points~\eqref{eq:x2}--\eqref{eq:x2_x3}, we return to the algebraic Friedmann constraint~\eqref{eq:y_apr}. For $c_2 > 0$ and $d_3 < 0$, the sign condition $H\dot{\phi} = (3H^2 + c_2\,\mathrm{e}^{2\phi})/(3d_3) < 0$ restricts the physical phase space strictly to Quadrant II ($H < 0, \dot{\phi} > 0$, contracting, $x < 0$) and Quadrant IV ($H > 0, \dot{\phi} < 0$, expanding, $x > 0$); any sign reversal of $H\dot{\phi}$ in an unconstrained $(H,\dot{\phi})$ portrait is forbidden as violating $\mathrm{e}^{2\phi} > 0$.

\begin{figure}[htbp]
    \centering
    \includegraphics[width=1\textwidth]{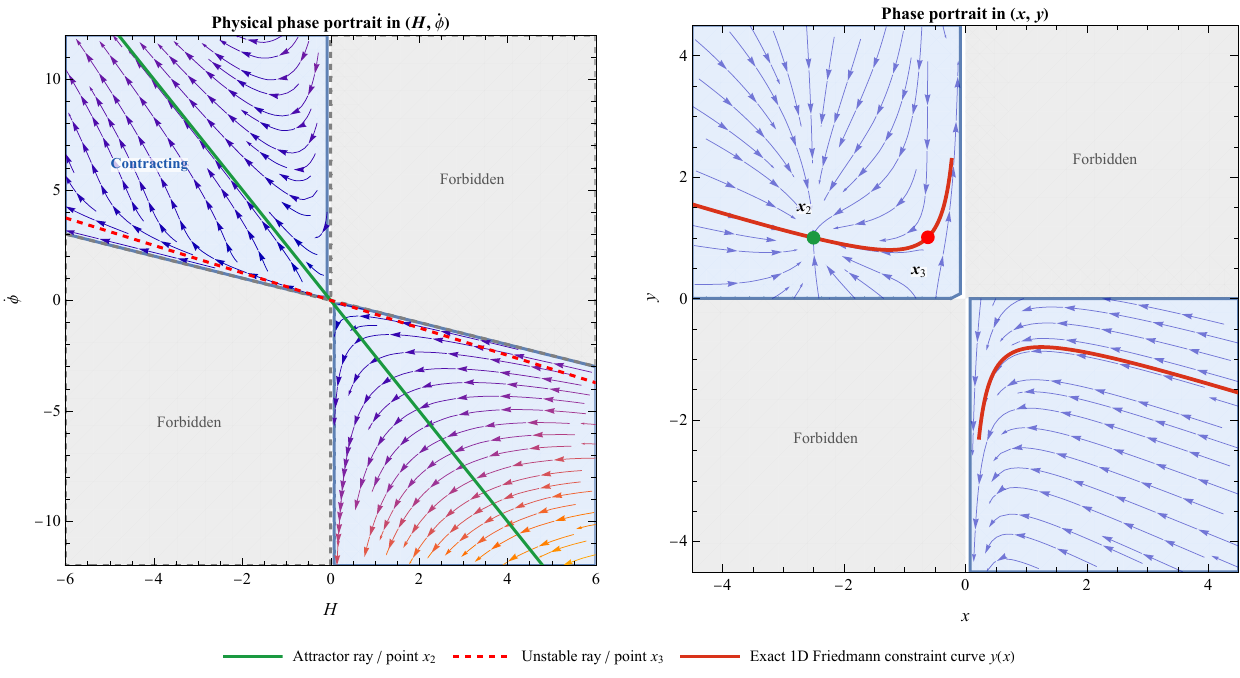}
    \caption{Physical Friedmann constraint manifold~\eqref{eq:y_apr} for the base APR model ($d_3 = -2$, $\chi = 0.4$, $\mu = 1.0099$). Physical trajectories obey $H\dot{\phi} < 0$ strictly (Quadrants II and IV). On the healthy contracting branch $x \in (-\infty, x_2)$, $x(t)$ increases monotonically toward the stable APR attractor $x_2 = -1/\chi = -2.5$, whereas the repelling fixed point $x_3 \approx -0.617$ and the Friedmann fold $x_{\mathrm{fold}} = -1/\sqrt{s} = -1.25$ lie in the perturbatively unstable region $x > x_2$.}
    \label{fig:phase_portrait}
\end{figure}

This single-valued parameterization directly clarifies the numerical dynamical-systems study of Ageeva and Sharofeev~\cite{Ageeva:2026atr}. Solving the quadratic first Friedmann equation for $H$ at fixed $v = -\mathrm{e}^{-\phi}\dot{\phi}$ splits the constraint into two sheets $H_{1,2}(v)$ meeting at the fold $v_{\mathrm{crit}} = -\sqrt{c_2/3}$. In our coordinate $x = e^{\phi}/H$, the two sheets unfold into the single smooth curve~\eqref{eq:y_apr}, whose extremum $\mathrm{d}y/\mathrm{d}x = 0$ occurs at $x_{\mathrm{fold}} = -\sqrt{3/c_2} = -1/\sqrt{s}$ (see Fig.~\ref{fig:phase_portrait}).

Extending~\eqref{eq:dx_apr} to the full two-dimensional autonomous system in $(x,y)$ with $\phi$ as evolution parameter gives
\begin{equation}
    \frac{\mathrm{d}y}{\mathrm{d}\phi} = -y + \frac{-2c_2^2\mu x^4 + 9d_3(c_2 x^2 - 3) - 3c_2 x^2(-4\mu + \kappa x - 4) + 9(\kappa x - 2\mu)}{3 d_3 x(c_2 x^2 + 3)} \equiv f_y(x,y).
    \label{eq:dy_apr}
\end{equation}
Because $\partial f_x/\partial y = 0$, the Jacobian matrix is lower triangular,
\begin{equation}
    J(x, y) = \begin{pmatrix}
        \dfrac{\partial f_x}{\partial x} & 0 \\[10pt]
        \dfrac{\partial f_y}{\partial x} & -1
    \end{pmatrix},
\end{equation}
with eigenvalues at any fixed point $(x_*, y_*)$ given by
\begin{equation}
    \lambda_1 = f_x'(x_*) = -\frac{x_*\!\left[2 c_2(2\mu + 1)x_* + 3\kappa\right]}{c_2 x_*^2 + 3}, \qquad
    \lambda_2 = -1 < 0,
    \label{eq:lyapunov_J}
\end{equation}
so Lyapunov stability is determined solely by the sign of $\lambda_1$. Evaluating~\eqref{eq:lyapunov_J} at the two fixed points~\eqref{eq:x2}--\eqref{eq:x2_x3} yields
\begin{align}
    \lambda_1(x_2) &= -(2\mu + 1 - 3\chi) = -(4 - n_S)(1 - \chi) < 0, \\
    \lambda_1(x_3) &= \frac{5 - 2\mu}{(2 - \chi)(2\mu + 1)}\,\frac{6(2\mu + 1 - 3\chi)}{c_2 x_3^2 + 3} > 0.
    \label{eq:lam1_x2_x3}
\end{align}
Thus the APR power-law solution~\eqref{exactsolution} with $(x_2, y_2)$ is strictly attracting as $t \to 0^-$ ($\phi \to +\infty$), whereas $(x_3, y_3)$ is strictly repelling across the entire physical parameter space. Comparing directly with Ageeva and Sharofeev~\cite{Ageeva:2026atr}, our analytical fixed points $x_2$ and $x_3$ reproduce their attracting ($\chi_1 \simeq 0.4009$) and repelling ($\chi_2 \simeq 1.6075$) fixed points for their benchmark parameter choice, together with the exact linearized convergence exponent $\gamma_1 = 2\mu + 1 - 3\chi = -\lambda_1(x_2)$ governing the sensitivity of trajectories approaching the attractor.

\subsection{Global stability in linear perturbations}
\label{subsec:global_stab}

To examine perturbative stability along the general off-attractor solution, we write the perturbed spatially flat FLRW metric in the unitary gauge $\delta\phi = 0$ as
\begin{equation}
    \mathrm{d}s^2 = -N^2\mathrm{d}t^2 + \gamma_{ij}\left(\mathrm{d}x^i + N^i\mathrm{d}t\right)\left(\mathrm{d}x^j + N^j\mathrm{d}t\right), \qquad
    \gamma_{ij} = a^2(t)\,\mathrm{e}^{2\zeta}\left(\mathrm{e}^h\right)_{ij},
\end{equation}
where $\zeta$ is the scalar curvature perturbation and $h_{ij}$ is the transverse-traceless tensor perturbation ($\partial^i h_{ij} = 0$, $h^i{}_i = 0$). Expanding the action~\eqref{eq:action_G24} to quadratic order and integrating out the non-dynamical shift and lapse perturbations yields~\cite{Kobayashi:2011nu}
\begin{equation}
    S^{(2)}_{hh} = \frac{1}{8}\int \mathrm{d}t\,\mathrm{d}^3 x\,a^3\left[\mathcal{G}_T\dot{h}_{ij}^2 - \frac{\mathcal{F}_T}{a^2}h_{ij,k}h_{ij,k}\right], \qquad
    S^{(2)}_{\zeta\zeta} = \int \mathrm{d}t\,\mathrm{d}^3 x\,a^3\left[\mathcal{G}_S\dot{\zeta}^2 - \frac{\mathcal{F}_S}{a^2}\zeta_{,i}\zeta_{,i}\right].
    \label{eq:S2_actions}
\end{equation}
For general $G_4 = G_4(\phi,X)$, the quadratic coefficients are
\begin{equation}
    \mathcal{G}_T = 2(G_4 - 2X G_{4X}), \qquad \mathcal{F}_T = 2G_4, \qquad
    \mathcal{G}_S = \frac{\Sigma}{\Theta^2}\mathcal{G}_T^2 + 3\mathcal{G}_T, \qquad
    \mathcal{F}_S = \frac{1}{a}\frac{\mathrm{d}}{\mathrm{d}t}\!\left(\frac{a\mathcal{G}_T^2}{\Theta}\right) - \mathcal{F}_T,
    \label{eq:GS_FS_def}
\end{equation}
where the auxiliary background functions $\Theta$ and $\Sigma$ are
\begin{align}
    \Theta &= -\dot{\phi}X G_{3X} + 2H G_4 - 8H X G_{4X} - 8H X^2 G_{4XX} + \dot{\phi}G_{4\phi} + 2\dot{\phi}X G_{4\phi X},
    \label{eq:Theta_def}\\
    \Sigma &= X G_{2X} + 2X^2 G_{2XX} + 12H\dot{\phi}X G_{3X} + 6H\dot{\phi}X^2 G_{3XX} - 2X G_{3\phi} - 2X^2 G_{3\phi X} - 6H^2 G_4 \nonumber \\
    &\quad + 6\left[H^2(7X G_{4X} + 16X^2 G_{4XX} + 4X^3 G_{4XXX}) - H\dot{\phi}(G_{4\phi} + 5X G_{4\phi X} + 2X^2 G_{4\phi XX})\right].
    \label{eq:Sigma_def}
\end{align}
Avoiding ghost and gradient instabilities requires $\mathcal{G}_T, \mathcal{F}_T, \mathcal{G}_S, \mathcal{F}_S > 0$, with tensor and scalar sound speeds squared $c_T^2 = \mathcal{F}_T/\mathcal{G}_T$ and $u_S^2 = \mathcal{F}_S/\mathcal{G}_S$; subluminal propagation additionally requires $c_T^2 \le 1$ and $u_S^2 \le 1$. It is convenient to introduce the dimensionless ratios
\begin{equation}
    g_S = \frac{2\mathcal{G}_S}{\mathcal{G}_T}, \qquad f_S = \frac{2\mathcal{F}_S}{\mathcal{G}_T}, \qquad u_S^2 = \frac{f_S}{g_S}.
    \label{eq:gS_fS_ratios}
\end{equation}

For the APR model with arbitrary $d_3$, substituting~\eqref{system1} and~\eqref{eq:y_apr} into~\eqref{eq:GS_FS_def} yields exact rational functions of $x$:
\begin{align}
    g_S(x) &= \frac{6\left(3 + c_2 x^2\right)^2}{\left(c_2 x^2 - 3\right)^2}, \qquad
    f_S(x) = -\frac{2\left(3 + c_2 x^2\right)\!\left[-21 d_3 - 24\mu + 6\kappa x + (c_2 d_3 + 8 c_2\mu)x^2\right]}{d_3\left(c_2 x^2 - 3\right)^2}, \label{eq:gS_fS_gen_d3}\\
   & u_S^2(x) = -\frac{-21 d_3 - 24\mu + 6\kappa x + (c_2 d_3 + 8 c_2\mu)x^2}{3 d_3\left(3 + c_2 x^2\right)}.
    \label{eq:uS2_gen_d3}
\end{align}
For the base APR model ($d_3 = -2$), these reduce to
\begin{align}
    g_S(x) &= 6\left(\frac{1 + s x^2}{1 - s x^2}\right)^2 > 0, \qquad
    f_S(x) = \frac{2(1 + s x^2)P_F(x)}{(1 - s x^2)^2}, \label{eq:gS_fS_apr}\\
    u_S^2(x) &= \frac{P_F(x)}{3(1 + s x^2)}, \qquad
    P_F(x) \equiv s(4\mu - 1)x^2 + \kappa x + (7 - 4\mu). \label{eq:gsfsus_apr}
\end{align}

\begin{figure}[htbp]
    \centering
    \includegraphics[width=0.92\textwidth]{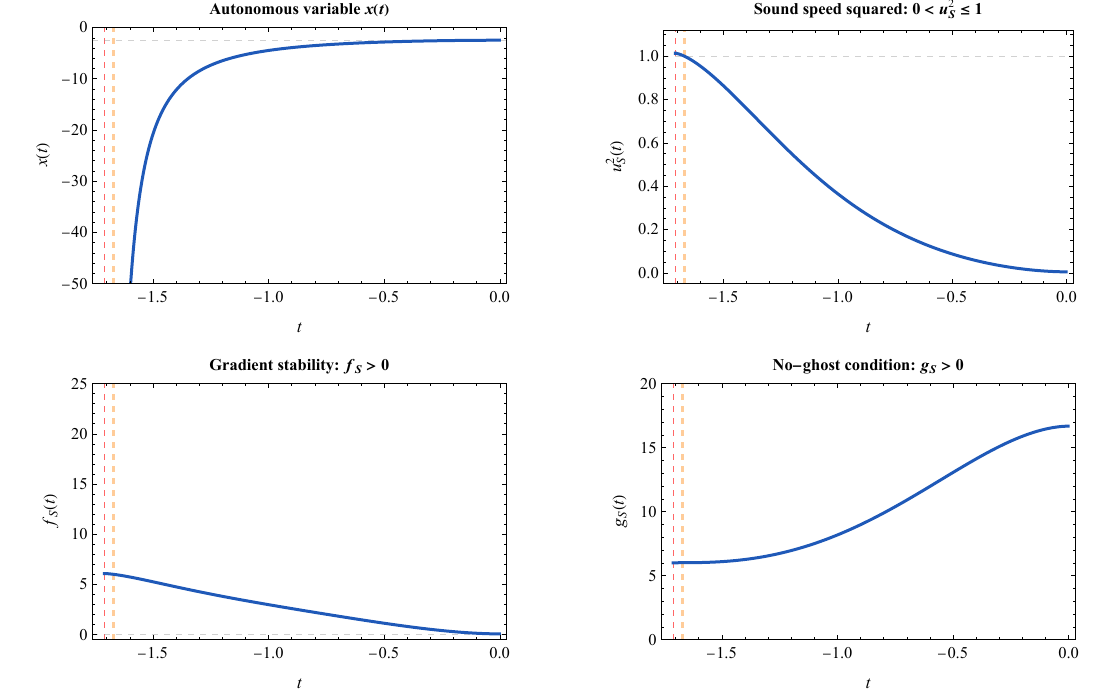}
    \caption{Exact time evolution of $x(t)$ for the benchmark APR model ($\chi = 0.4$, $\mu = 1.0099$, $\phi_0 = 0$) from birth $t_* = -1.7109$ to $t \to 0^-$. The vertical orange dashed line marks the transition to subluminal scalar propagation at $t_{\mathrm{sup}}/t_* = 0.9766$ and vertical red dashed line is the singularity at $t_*$.}
    \label{fig:benchmark_time}
\end{figure}

These relations (see Fig.~\ref{fig:benchmark_time}) establish the global perturbative health of the contracting branch $x < x_2$. First, scalar ghosts are absent everywhere on $x < x_2$: $g_S(x) \ge 6 > 0$ globally, diverging only at the fold $x_{\mathrm{fold}} = -1/\sqrt{s} \in (x_2, x_3)$ where $\Theta(x) = 0$. Second, on $x < x_2$ the quadratic polynomial $P_F(x)$ remains strictly positive for all $\mu > 1$ (its minimum lies at $x_{\mathrm{vert}} = -\frac{\kappa}{2s(4\mu-1)} > x_2$ and $P_F(x_2) = \frac{4}{\chi}(1-\chi)(\mu-1) > 0$), guaranteeing gradient stability $f_S > 0$, $u_S^2 > 0$ throughout the contracting history. By contrast, on $(x_2, x_3)$ the polynomial $P_F(x)$ is negative almost everywhere, ruling out the $x > x_2$ basin of attraction and analytically confirming the central conclusion of Ageeva and Sharofeev~\cite{Ageeva:2026atr} that attraction toward a background does not guarantee perturbative viability.

Finally, the base model exhibits a brief superluminal epoch immediately after $t_*$ whenever $\mu > 1$. At exact scale invariance ($\mu = 1$), $1 - u_S^2(x) = -2x/(1 + s x^2) > 0$ for all $x < 0$, so propagation is strictly subluminal everywhere. For $\mu > 1$, however, $u_S^2(-\infty) = (4\mu - 1)/3 > 1$, so every $d_3 = -2$ trajectory crosses $u_S^2 = 1$ at $x_{\mathrm{sup}} = [-\kappa - \sqrt{\kappa^2 + 64 s(\mu-1)^2}]/[8 s(\mu-1)]$. At the benchmark ($\chi = 0.4$, $\mu = 1.0099$), we find $x_{\mathrm{sup}} = -237.69$ and $t_{\mathrm{sup}}/t_* = 0.9766$ with $\max u_S^2 = 1.0132$, confining mild superluminality to the earliest part of the contracting duration. As emphasized in Ref.~\cite{Ageeva:2026atr}, mild superluminality is distinct from ghost or gradient instabilities and reflects a UV-completion preference rather than a classical IR pathology; we show in Section~\ref{subsec:alphamodel} how varying $d_3$ removes it altogether.

\subsection{Free $d_3$}
\label{subsec:alphamodel}

\begin{figure}[htbp]
    \centering
    \includegraphics[width=0.94\textwidth]{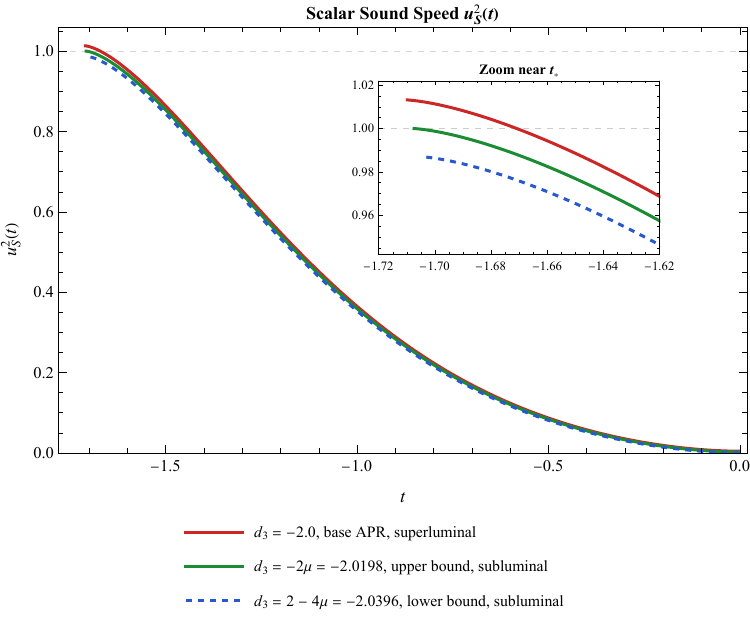}
    \caption{ Scalar sound speed squared $u_S^2(t)$ across the contracting branch for $(\chi, \mu) = (0.4, 1.0099)$, showing that $d_3 \le -2\mu$ eliminates early-time superluminality completely.}
    \label{fig:varying_d3}
\end{figure}

Freeing parameter $d_3$ from $d_3=-2$ condition preserves both the Appell $F_1$ integrability and the birth-time exponent $p = \frac{2\mu}{2\mu+1}$, while shifting the scalar sound speed squared at the attractor and in the early past to
\begin{equation}
    u_S^2(x_2) = -\frac{(2\chi + d_3)(d_3 + 4\mu - 2)}{3 d_3^2}, \qquad
    1 - u_S^2(-\infty) = \frac{4(d_3 + 2\mu)}{3 d_3}.
    \label{eq:uS2_d3}
\end{equation}
Requiring $u_S^2(x_2) > 0$ and $u_S^2(-\infty) \le 1$ (for $d_3 < 0$) isolates the strictly subluminal window
\begin{equation}
    2 - 4\mu \;<\; d_3 \;\le\; -2\mu.
    \label{eq:d3_window}
\end{equation}
As illustrated in Fig.~\ref{fig:varying_d3}, every model in~\eqref{eq:d3_window} satisfies $0 < u_S^2(x) < 1$ across the entire contracting branch $t \in (t_*, 0)$, eliminating the early-time superluminal phase of the $d_3 = -2$ base model  completely.
At the upper boundary $d_3 = -2\mu$, both $G_3(\phi,X)$ and the $X\ln X$ term in $G_2$ vanish identically, leaving the simpler $G_2 + G_4(\phi)R$ action
\begin{equation}
    G_2(\phi,X) = \hat{g}\,e^{2\mu\phi}\!\left(c_2 e^{2\phi} - \kappa e^\phi\sqrt{2X}\right),
    \qquad G_3 = 0, \qquad G_4(\phi) = \frac{\hat{g}}{2}\,e^{2\mu\phi}.
\end{equation}
Transforming to the Einstein frame (see Section~\ref{subsec:einstein_duality}) and introducing the canonically normalized field $\varphi \equiv \sqrt{6}\,\mu\,\phi$ ($\tilde{X}_{\mathrm{can}} = 6\mu^2\tilde{X}$) gives
\begin{equation}
    \tilde{G}_2(\varphi,\tilde{X}_{\mathrm{can}}) = \frac{1}{2}\!\left(\sqrt{2\tilde{X}_{\mathrm{can}}} - \frac{\kappa}{\sqrt{6}\,\mu\sqrt{\hat{g}}}\,e^{\frac{1-\mu}{\sqrt{6}\mu}\varphi}\right)^2 - V_{\mathrm{eff}}(\varphi),
    \qquad
    V_{\mathrm{eff}}(\varphi) \equiv \left(\frac{\kappa^2}{12\mu^2} - c_2\right)\frac{1}{\hat{g}}\,e^{\frac{2(1-\mu)}{\sqrt{6}\mu}\varphi}.
\end{equation}
Thus the $d_3 = -2\mu$ model is the $k$-essence deformation of $F(R)$ gravity by a cuscuton-like $\sqrt{2\tilde{X}_{\mathrm{can}}}$ term.

\section{Einstein-Frame Duality}
\label{subsec:einstein_duality}

To clarify the physical meaning of the contracting solutions studied in Section~\ref{sec:nostrong}, we now transform the subclass with purely field-dependent non-minimal coupling $G_4(\phi) = \frac{1}{2}\hat{g}\,M_{\mathrm{Pl}}^2 e^{2\mu\phi}$, corresponding to $f_4(Z) = 1$, to the Einstein frame. Under the conformal rescaling
\begin{equation}
    \tilde{g}_{\mu\nu} = \Omega^2(\phi)\,g_{\mu\nu}, \qquad
    \Omega^2(\phi) \equiv \frac{2G_4(\phi)}{M_{\mathrm{Pl}}^2} = \hat{g}\,e^{2\mu\phi},
    \label{eq:conformal_map}
\end{equation}
the geometric quantities transform as $\sqrt{-g} = \Omega^{-4}\sqrt{-\tilde{g}}$, $X = \Omega^2\tilde{X}$, $R = \Omega^2(\tilde{R} + 6\mu\tilde{\Box}\phi + 12\mu^2\tilde{X})$, and $\Box\phi = \Omega^2(\tilde{\Box}\phi + 4\mu\tilde{X})$~\cite{Bettoni:2013diz}.

For any Horndeski theory with $G_4(\phi)$ and $G_5=0$, the Einstein-frame Horndeski functions are
\begin{align}
    \tilde{G}_2^{\mathrm{raw}}(\phi,\tilde{X}) &= \frac{M_{\mathrm{Pl}}^4\,G_2(\phi,\Omega^2\tilde{X})}{(2G_4)^2} - \frac{4M_{\mathrm{Pl}}^2\,G_3(\phi,\Omega^2\tilde{X})G_{4\phi}}{(2G_4)^2}\,\tilde{X} + \frac{6M_{\mathrm{Pl}}^2\,G_{4\phi}^2}{(2G_4)^2}\,\tilde{X}, \label{eq:G2_E_raw}\\
    \tilde{G}_3^{\mathrm{raw}}(\phi,\tilde{X}) &= M_{\mathrm{Pl}}^2\,\frac{G_3(\phi,\Omega^2\tilde{X})}{2G_4}, \qquad
    \tilde{G}_4 = \frac{M_{\mathrm{Pl}}^2}{2}. \label{eq:G34_E_raw}
\end{align}
After substituting~\eqref{eq:G2_gen}--\eqref{eq:G4_gen} and integrating by parts (see Appendix~\ref{app:SR_ein}), we get
\begin{align}
    \tilde{G}_4 &= \frac{M_{\mathrm{Pl}}^2}{2}, \qquad
    \tilde{G}_3(\phi,\tilde{X}) = M_{\mathrm{Pl}}^2 f_3(Z) + \frac{M_{\mathrm{Pl}}^2}{2}(d_3 + 2\mu)\ln\!\left(\frac{\tilde{X}}{M_{\mathrm{Pl}}^2}\right), \label{eq:G34_E_gen}\\
    \tilde{G}_2(\phi,\tilde{X}) &= \frac{M_{\mathrm{Pl}}^4}{\hat{g}}\,e^{2(1-\mu)\phi} f_2(Z) - 4\mu M_{\mathrm{Pl}}^2\tilde{X}\,f_3(Z) + 2\mu(\mu - d_3)M_{\mathrm{Pl}}^2\tilde{X}, \label{eq:G2_E_gen}
\end{align}
where $Z = \hat{g}\,e^{2(\mu-1)\phi}(\tilde{X}/M_{\mathrm{Pl}}^2)$.

It is worth noting how the scale-covariant class~\eqref{eq:G2_gen}--\eqref{eq:G4_gen} relates to this conformal map. For any $\mu \neq 1$, the constant field rescaling $\bar{\phi} \equiv (1-\mu)\phi$ (so $\tilde{X} = \bar{X}/(1-\mu)^2$ and $Z = \frac{\hat{g}}{(1-\mu)^2}\bar{Z}$ with $\bar{Z} \equiv \bar{X} e^{-2\bar{\phi}}/M_{\mathrm{Pl}}^2$) transforms~\eqref{eq:G34_E_gen}--\eqref{eq:G2_E_gen} into the form
\begin{equation}
    \tilde{G}_2 = M_{\mathrm{Pl}}^4 e^{2\bar{\phi}}\,\bar{f}_2(\bar{Z}), \qquad
    \tilde{G}_3\,\tilde{\Box}\phi = M_{\mathrm{Pl}}^2\!\left[\bar{f}_3(\bar{Z}) + \frac{d_3 + 2\mu}{2(1-\mu)}\ln\!\left(\frac{\bar{X}}{M_{\mathrm{Pl}}^2}\right)\right]\tilde{\Box}\bar{\phi}, \qquad
    \tilde{G}_4 = \frac{M_{\mathrm{Pl}}^2}{2},
\end{equation}
up to a total derivative, with 
\begin{equation}
   \bar{f}_3(\bar{Z}) = (1-\mu)^{-1} f_3\left(\frac{\hat{g}\bar{Z}}{(1-\mu)^2}\right),
  \end{equation} 
  \begin{equation}
   \bar{f}_2(\bar{Z}) = \hat{g}^{-1}f_2\left(\frac{\hat{g}\bar{Z}}{(1-\mu)^2}\right) + \frac{2\mu}{(1-\mu)^2}\bar{Z}\left[\mu - d_3 - 2 f_3\left(\frac{\hat{g}\bar{Z}}{(1-\mu)^2}\right)\right].
\end{equation}
 Thus, for $\mu \neq 1$, the Einstein-frame dual is itself a minimally coupled ($\bar{\mu}=0$, $\bar{f}_4=1$) member of the same scale-covariant family~\eqref{eq:G2_gen}--\eqref{eq:G4_gen}. In other words, rather than generating a separate integrable family, the conformal map selects the minimally coupled representative of the same conformally equivalent theory while transforming the background geometry. Only the case with $\mu = 1$ stands apart. The rescaling degenerates, $Z = \hat{g}\tilde{X}/M_{\mathrm{Pl}}^2$ loses all $\phi$-dependence, and~\eqref{eq:G34_E_gen}--\eqref{eq:G2_E_gen} become a shift-symmetric Horndeski theory $\tilde{G}_2(\tilde{X}), \tilde{G}_3(\tilde{X})$.

Within this Einstein-frame representation, the choice $f_4(Z) = 1$, $f_2(Z) = c_2 + c_0 Z$, $f_3(Z) = f_{30} = \mathrm{const}$, and $d_3 = -2\mu$ gives $\tilde{G}_4 = M_{\mathrm{Pl}}^2/2$, $\tilde{G}_3 = \mathrm{const}$, and $\tilde{G}_2 = (c_0 - 4\mu f_{30} + 6\mu^2)M_{\mathrm{Pl}}^2\tilde{X} - V(\phi)$. For $c_0 - 4\mu f_{30} + 6\mu^2 > 0$ and $c_2 < 0$, this describes canonical power-law inflation with an exponential potential~\cite{Lucchin:1984yf, Halliwell:1986ja} $V(\phi) = -(c_2 M_{\mathrm{Pl}}^4/\hat{g})e^{2(1-\mu)\phi}$.\footnote{Explicitly, the constant $\tilde{G}_3 = M_{\mathrm{Pl}}^2 f_{30}$ drops out as a total derivative $-\tilde{G}_3\tilde{\Box}\phi$, while the $e^{\pm 2(\mu-1)\phi}$ and $\hat{g}$ factors in $c_0 Z$ cancel identically to give $\tilde{G}_2(\phi,\tilde{X}) = K M_{\mathrm{Pl}}^2\tilde{X} + (c_2 M_{\mathrm{Pl}}^4/\hat{g})\,e^{2(1-\mu)\phi}$ with $K \equiv c_0 - 4\mu f_{30} + 6\mu^2$. Rescaling to the canonically normalized field $\varphi \equiv \sqrt{K}\,M_{\mathrm{Pl}}\,\phi$ ($\tilde{X}_{\mathrm{can}} = K M_{\mathrm{Pl}}^2\tilde{X}$) gives $\tilde{\mathcal{L}} = \frac{M_{\mathrm{Pl}}^2}{2}\tilde{R} + \tilde{X}_{\mathrm{can}} - V(\varphi)$ with $V(\varphi) = -(c_2 M_{\mathrm{Pl}}^4/\hat{g})\exp\!\big[\frac{2(1-\mu)}{\sqrt{K}}\frac{\varphi}{M_{\mathrm{Pl}}}\big]$, driving power-law inflation $\tilde{a}\propto \tilde{t}^{p_E}$ with $p_E = K/[2(\mu-1)^2]$.} Whenever $f_2(Z)$ is nonlinear in $Z$ (such as the $-\kappa\sqrt{2Z}$ term of the APR model) or $d_3 \neq -2\mu$, we instead get a non-canonical $k$-inflation~\cite{Armendariz-Picon:1999hyi} or cubic-Galileon inflation model~\cite{Kobayashi:2010cm} (see Appendix~\ref{app:SR_ein}).

In both cases, the background metric transforms as $\mathrm{d}\tilde{t} = \sqrt{\hat{g}}\,e^{\mu\phi}\,\mathrm{d}t$, $\tilde{a} = \sqrt{\hat{g}}\,e^{\mu\phi}\,a$, and
\begin{equation}
    \tilde{H} = \frac{M_{\mathrm{Pl}}}{\sqrt{\hat{g}}}\,e^{(1-\mu)\phi}\!\left(\frac{1}{x} + \mu y\right).
\end{equation}
Thus a contracting Jordan-frame universe, $H < 0$, with $\dot{\phi} > 0$ and $\mu x y < -1$ corresponds directly to an expanding Einstein-frame universe with $\tilde{H} > 0$.

\section{Conclusion}\label{sec:con}

In this paper, starting from the requirement of scale-covariance, we have constructed a general class of scale-covariant $G_2$--$G_4$ Lagrangians within the Horndeski framework whose Friedmann equations are integrable in quadratures, giving the full time evolution of $\phi(t)$ and $H(t)$. Moreover, for $G_4 = G_4(\phi)$, an appropriate choice of the functions $f_i(Z)$ makes the proposed class of integrable models dual in the Einstein frame to canonical power-law inflation or to $k$- and cubic-Galileon inflation.

To test this formalism on a healthy model that can be extended to a full bounce evolution, we considered the Ageeva--Petrov--Rubakov no-strong-coupling bounce model~\cite{Ageeva:2022asq}. We showed that their power-law ansatz $H = \chi/t$, $e^{-\phi} = -t$ is indeed an attractor. This attractor has a full $t \to -\infty$ history, whereas any off-attractor contracting solution is strictly past-incomplete. Choosing an appropriate value of $\phi_0$ (see Eq.~(\ref{eq:app_tstar})) can shift the finite birth time $t_*$ arbitrarily far into the past, but the singularity never disappears. In the Einstein frame,  $t = t_*$ corresponds to a kination Big Bang singularity, with $\tilde{a} \propto (\Delta\tilde{t})^{1/3} \propto (\Delta t)^{1/2}$ and $\tilde{H} \propto (\Delta\tilde{t})^{-1} \propto (\Delta t)^{-3/2}$ as $\Delta\tilde{t} \to 0^+$. Otherwise, throughout the rest of the contracting branch as $t \to 0^-$, the evolution remains free of ghost and gradient instabilities. More broadly, this example shows that constructing a past-complete, non-singular background via a particular Ansatz does not guarantee past-completeness of general off-attractor solutions.  Therefore, checking the full  phase space is necessary to determine whether a bouncing model truly avoids an initial singularity.

In the base APR model ($d_3=-2$), the general solution has a brief superluminal epoch right after $t_*$ whenever $\mu > 1$. However, varying $d_3$ within the window $d_3 \in (2 - 4\mu, -2\mu]$ makes scalar propagation strictly subluminal even at early times. At the upper boundary $d_3 = -2\mu$, both $G_3$ and the $X\ln X$ term vanish, and the model reduces to a $k$-essence deformation of $F(R)$ gravity by a cuscuton-like term.

Complementing our analytical derivation, a recent numerical study~\cite{Ageeva:2026atr} analyzed the phase portraits of the same bounce model and reached consistent conclusions and asymptotics, including the boundary behavior $H \to 0^-$ and $\phi \to -\infty$ at $t_*$. Our analytical solution expresses $H(x)$, $e^{\phi(x)}$, and $a(x)$ explicitly as products of powers of $x$ and gives $t(x)$ in closed form via the Appell $F_1$ function.

We note that the limitations of our analysis point to natural directions for future research. The most direct one is to extend the scale-covariant construction to the  case $G_5 \neq 0$, including scalar-coupled Gauss--Bonnet terms. Another continuation is a full analysis of strong-coupling bounds (see, e.g.,~\cite{Ageeva:2023nwf}) and primordial perturbations on the off-attractor background of the APR bounce model, as well as matching the general contracting branch through the bounce to post-bounce expansion.

The investigation was conducted under the state assignment of Lomonosov Moscow State University.

\appendix

\section{Exact Integration and Asymptotic Behavior of the APR Model}\label{app:asy_APR}
In this appendix we integrate the background equations of the base APR model in closed form and derive the asymptotic behavior near both $t \to 0^-$ and $t \to t_*^+$. Throughout this appendix we work in units $M_{\mathrm{Pl}} = 1$.

Starting from the APR Friedmann equations~\eqref{eq:apr_F1}--\eqref{eq:apr_F2}, we specialize to the base APR model~\eqref{eq:c2_kappa_base}. Separating variables in~\eqref{eq:dx_apr} and expanding in partial fractions gives
\begin{equation}
    \mathrm{d}\phi = -\frac{c_2 x^2 + 3}{3s(2\mu + 1)\,x(x - x_2)(x - x_3)}\,\mathrm{d}x
    = \left(\frac{\alpha_1}{x} - \frac{\alpha_2}{x - x_2} - \frac{\alpha_3}{x - x_3}\right)\mathrm{d}x,
    \label{eq:app_dphi_pf}
\end{equation}
with residues $\alpha_1, \alpha_2, \alpha_3$ given in~\eqref{eq:alphas}. Integrating~\eqref{eq:app_dphi_pf} immediately yields $e^{\phi(x)}$ and $H(x) = e^{\phi(x)}/x$ in~\eqref{eq:exact_profiles}.

To obtain the time dependence $t(x)$, we substitute $\mathrm{d}\phi = e^{\phi}y(x)\,\mathrm{d}t$ with $y(x) = -(c_2 x^2 + 3)/(6x)$ into~\eqref{eq:app_dphi_pf}. The factor $c_2 x^2 + 3$ cancels identically, leaving
\begin{equation}
    \mathrm{d}t = \frac{P\,e^{-\phi(x)}}{(x - x_2)(x - x_3)}\,\mathrm{d}x, \qquad
    P \equiv \frac{2}{s(2\mu + 1)} > 0.
    \label{eq:app_dt_dx}
\end{equation}
Similarly, expanding $\mathrm{d}\ln a/\mathrm{d}x = H\,\mathrm{d}t/\mathrm{d}x = P/[x(x - x_2)(x - x_3)]$ in partial fractions and integrating yields $a(x)$ in~\eqref{eq:exact_profiles} with exponents~\eqref{eq:betas}.

On the healthy contracting branch $x < x_2 < x_3 < 0$, both $x - x_2$ and $x - x_3$ are negative, so $\dot{x} > 0$ everywhere and $x(t)$ increases monotonically from $-\infty$ to $x_2$. Fixing $t = 0$ at $x = x_2$ and introducing the positive variables
\begin{equation}
    L \equiv x_2 - x > 0, \qquad d \equiv x_3 - x_2 > 0,
\end{equation}
we have $|x| = |x_2| + L$, $|x - x_2| = L$, $|x - x_3| = d + L$, and $\mathrm{d}x = -\mathrm{d}L$. Integrating~\eqref{eq:app_dt_dx} from $L = 0$ to $L$ gives
\begin{equation}
    t(L) = -P e^{-\phi_0}\int_0^L v^{\alpha_2 - 1}\,(|x_2| + v)^{-\alpha_1}\,(d + v)^{\alpha_3 - 1}\,\mathrm{d}v.
    \label{eq:app_t_L_int}
\end{equation}
Rescaling the integration variable to $u = v/L \in [0, 1]$ brings~\eqref{eq:app_t_L_int} into the form
\begin{equation}
    t(L) = -P e^{-\phi_0}\,L^{\alpha_2}\,|x_2|^{-\alpha_1}\,d^{\alpha_3 - 1}\int_0^1 u^{\alpha_2 - 1}\left(1 + \frac{L}{|x_2|}u\right)^{-\alpha_1}\left(1 + \frac{L}{d}u\right)^{\alpha_3 - 1}\mathrm{d}u.
    \label{eq:app_t_u}
\end{equation}
Comparing~\eqref{eq:app_t_u} with Picard's integral representation of the Appell $F_1$ hypergeometric function,
\begin{equation}
    F_1(a; b_1, b_2; c; z_1, z_2) = \frac{\Gamma(c)}{\Gamma(a)\Gamma(c - a)}\int_0^1 u^{a - 1}(1 - u)^{c - a - 1}(1 - z_1 u)^{-b_1}(1 - z_2 u)^{-b_2}\,\mathrm{d}u,
\end{equation}
for $a = \alpha_2$, $c = \alpha_2 + 1$, $b_1 = \alpha_1$, $b_2 = 1 - \alpha_3$, $z_1 = -L/|x_2|$, and $z_2 = -L/d$, we obtain the closed-form time map
\begin{equation}
    t(L) = -\frac{P e^{-\phi_0}}{\alpha_2}\,L^{\alpha_2}\,|x_2|^{-\alpha_1}\,d^{\alpha_3 - 1}\,F_1\!\left(\alpha_2;\,\alpha_1,\,1 - \alpha_3;\,\alpha_2 + 1;\,-\frac{L}{|x_2|},\,-\frac{L}{d}\right).
    \label{eq:app_t_appell}
\end{equation}
Because both arguments $-L/|x_2|$ and $-L/d$ remain strictly negative for all $L > 0$, this expression stays real and free of branch cuts along the entire contracting trajectory.

As $v \to \infty$, the integrand of~\eqref{eq:app_t_L_int} decays as $v^{\alpha_2 - \alpha_1 + \alpha_3 - 2} = v^{-1 - p}$ with $p = 2\mu/(2\mu+1) > 0$ from~\eqref{eq:exp_ids}. Hence~\eqref{eq:app_t_L_int} converges as $L \to \infty$, proving that every non-attractor trajectory begins at a finite past time $t_* = \lim_{L\to\infty} t(L) < 0$. Substituting $u = |x_2|/(|x_2| + v) \in [0, 1]$ into~\eqref{eq:app_t_L_int}, where $v = |x_2|(1 - u)/u$, $\mathrm{d}v = -|x_2|\,\mathrm{d}u/u^2$, and $d + v = (|x_2|/u)\big(1 - \frac{x_3}{x_2}u\big)$ since $1 - d/|x_2| = x_3/x_2 \in (0, 1)$, we obtain
\begin{equation}
\begin{split}
    t_* &= -P e^{-\phi_0}\,|x_2|^{-p}\int_0^1 u^{p - 1}(1 - u)^{\alpha_2 - 1}\left(1 - \frac{x_3}{x_2}u\right)^{\alpha_3 - 1}\mathrm{d}u
    \\&= -P e^{-\phi_0}\,|x_2|^{-p}\,B(\alpha_2, p)\,{}_2F_1\!\left(1 - \alpha_3,\,p;\,\alpha_2 + p;\,\frac{x_3}{x_2}\right),
    \end{split}
    \label{eq:app_tstar}
\end{equation}
where $B(\alpha_2, p) = \Gamma(\alpha_2)\Gamma(p)/\Gamma(\alpha_2 + p)$ is the Euler beta function.

We now extract the explicit behavior of $\phi(t)$, $H(t)$, and $a(t)$ near both boundaries of the evolution.

\paragraph{Near the attractor ($t \to 0^-$, $L \to 0^+$).}
Write $x(t) = x_2 - L(t)$ with $L(t) > 0$ small. At leading order, $e^{-\phi} \simeq -t$, so~\eqref{eq:exact_profiles} gives
\begin{equation}
    e^{-\phi_0}\frac{1}{-t} \simeq |x_2|^{\alpha_1} L^{-\alpha_2} |x_2 - x_3|^{-\alpha_3},
\end{equation}
which inverts to
\begin{equation}
    L(t) = C_0\,(-t)^{1/\alpha_2} + \mathcal{O}\!\left((-t)^{2/\alpha_2}\right), \qquad
    C_0 \equiv \left(\frac{e^{-\phi_0}}{|x_2|^{\alpha_1}|x_2 - x_3|^{-\alpha_3}}\right)^{-1/\alpha_2} > 0, \qquad
    \frac{1}{\alpha_2} = 2\mu + 1 - 3\chi.
    \label{eq:app_L_near0}
\end{equation}
Expanding the constraint~\eqref{eq:y_apr} around $x_2 = -1/\chi$ with $c_2 = 3\chi(2 - \chi)$ and $d_3 = -2$ yields $y(x_2) = 1$ and $y'(x_2) = -\chi(1 - \chi)$, so that
\begin{equation}
    \frac{\mathrm{d}}{\mathrm{d}t}\!\left(e^{-\phi}\right) = -y(x_2 - L) = -1 - \chi(1 - \chi)\,L(t) + \mathcal{O}(L^2).
\end{equation}
Integrating this relation from $t = 0$ and substituting $H(t) = e^{\phi(t)}/(x_2 - L)$ gives the next-to-leading-order approach to the APR attractor:
\begin{align}
    \phi(t) &= -\ln(-t) + A\,(-t)^{1/\alpha_2} + \mathcal{O}\!\left((-t)^{2/\alpha_2}\right), \label{eq:app_phi_near0}\\
    H(t) &= \frac{\chi}{t}\left[1 + B\,(-t)^{1/\alpha_2} + \mathcal{O}\!\left((-t)^{2/\alpha_2}\right)\right], \label{eq:app_H_near0}
\end{align}
with the exact coefficients
\begin{equation}
    A = -\frac{\chi(1 - \chi)}{1 + \alpha_2^{-1}}\,C_0, \qquad
    B = -\chi\left(1 + \frac{1 - \chi}{1 + \alpha_2^{-1}}\right)C_0.
    \label{eq:app_AB}
\end{equation}
Meanwhile, Eq.~\eqref{eq:exact_profiles} gives $a(t) \propto L^{\beta_2} \propto (-t)^{\beta_2/\alpha_2} = (-t)^\chi$, recovering the APR power-law attractor identically as $t \to 0^-$.

\paragraph{Near the past singularity ($t \to t_*^+$, $L \to \infty$).}
Defining $\Delta t \equiv t - t_* > 0$, the large-$v$ tail of~\eqref{eq:app_t_L_int} gives
\begin{equation}
    \Delta t = P e^{-\phi_0}\int_L^\infty v^{-1 - p}\left[1 + \mathcal{O}(v^{-1})\right]\mathrm{d}v
    \simeq \frac{P e^{-\phi_0}}{p}\,L^{-p}.
\end{equation}
Inverting for $x(t) \simeq -L(t)$ with $p = 2\mu/(2\mu + 1)$ yields
\begin{equation}
    x(t) \simeq -\left[\frac{2\mu}{(2\mu + 1)P e^{-\phi_0}}\,\Delta t\right]^{-\frac{2\mu + 1}{2\mu}}.
    \label{eq:app_x_near_tstar}
\end{equation}
Substituting~\eqref{eq:app_x_near_tstar} into~\eqref{eq:exact_profiles} and~\eqref{eq:y_apr}, and using $\alpha_1 - \alpha_2 - \alpha_3 = -1/(2\mu + 1)$ together with $\beta_1 + \beta_2 + \beta_3 = 0$, we obtain the leading past asymptotics as $\Delta t \to 0^+$:
\begin{align}
    e^{\phi(t)} &\propto L^{-\frac{1}{2\mu + 1}} \propto (\Delta t)^{\frac{1}{2\mu}} \to 0, &
    \dot{\phi}(t) &= y(x)e^{\phi(t)} \propto (\Delta t)^{-1} \to +\infty, \\
    H(t) &= \frac{e^{\phi(t)}}{x(t)} \propto -(\Delta t)^{1 + \frac{1}{\mu}} \to 0^-, &
    \dot{H}(t) &\propto -(\Delta t)^{\frac{1}{\mu}} \to 0^-, \qquad
    a(t) \to a_0.
\end{align}
Thus, as $t \to t_*^+$, the Jordan-frame scale factor approaches a finite constant and the Hubble rate vanishes, while $\phi \to -\infty$, $\dot{\phi} \to +\infty$, and the effective Planck mass squared $\mathcal{G}_T = \hat{g}e^{2\mu\phi} \propto \Delta t$ vanishes linearly.

\section{To slow-roll or not to slow-roll: Einstein Frame Analysis}\label{app:SR_ein}
We first complete the conformal transformation of the scale-covariant subclass with $G_4(\phi) = \frac{1}{2}\hat{g}\,M_{\mathrm{Pl}}^2 e^{2\mu\phi}$ ($f_4(Z) = 1$) to the Einstein frame. Substituting~\eqref{eq:G2_gen}--\eqref{eq:G4_gen} with $f_4 = 1$ and $G_{4\phi}/G_4 = 2\mu$ into~\eqref{eq:G2_E_raw} gives $\ln(X/M_{\mathrm{Pl}}^2) = \ln(\tilde{X}/M_{\mathrm{Pl}}^2) + \ln\hat{g} + 2\mu\phi$. Because the shift-cancellation relation~\eqref{eq:shift_cancel} holds, the logarithmic contributions to $\tilde{G}_2^{\mathrm{raw}}$ combine into
\begin{equation}
    \Omega^{-4} k(\phi)\Omega^2\tilde{X}\ln\!\frac{\Omega^2\tilde{X}}{M_{\mathrm{Pl}}^2}
    - 4\mu\,\Omega^{-2} h(\phi)\tilde{X}\ln\!\frac{\Omega^2\tilde{X}}{M_{\mathrm{Pl}}^2}
    = \Omega^{-2}\tilde{X}\!\left[k(\phi) - 2h'(\phi)\right]\ln\!\frac{\Omega^2\tilde{X}}{M_{\mathrm{Pl}}^2} \equiv 0.
    \label{eq:log_cancel_E}
\end{equation}
Thus the $\tilde{X}\ln(\tilde{X}/M_{\mathrm{Pl}}^2)$, $\tilde{X}\ln\hat{g}$, and $\phi\tilde{X}$ terms cancel identically between $\sqrt{-g}\,G_2$ and $-\sqrt{-g}\,G_3\Box\phi$. Integrating the remaining $\phi$-only piece $\frac{h_0}{\hat{g}}M_{\mathrm{Pl}}^2(\ln\hat{g} + 2\mu\phi)\tilde{\Box}\phi$ of $-\tilde{G}_3^{\mathrm{raw}}\tilde{\Box}\phi$ by parts into $\tilde{G}_2$ via $-\tilde{f}(\phi)\tilde{\Box}\phi \simeq -2\tilde{f}'(\phi)\tilde{X}$ contributes $-\frac{4\mu h_0}{\hat{g}}M_{\mathrm{Pl}}^2\tilde{X}$. Substituting $h_0 = \frac{\hat{g}}{2}(d_3 + 2\mu)$ and $\tilde{Z} \equiv \hat{g}\,e^{2(\mu-1)\phi}(\tilde{X}/M_{\mathrm{Pl}}^2) = Z$ directly reproduces Eqs.~\eqref{eq:G34_E_gen}--\eqref{eq:G2_E_gen}. For the APR choice $f_3 = d_3 + 2\mu$, the quadratic kinetic terms in~\eqref{eq:G2_E_gen} combine into $-6\mu(d_3 + \mu)M_{\mathrm{Pl}}^2\tilde{X}$.

This mapping holds as a pure Einstein-frame $G_2 + G_3$ theory ($\tilde{G}_4 = M_{\mathrm{Pl}}^2/2$, $c_T^2 = 1$) if and only if $G_{4X} = 0$ (and $G_5 = 0$); when $G_{4X} \neq 0$, a pure conformal rescaling cannot remove the kinetic non-minimal coupling. For all contracting models with $0 < \chi < 1$ and $\mu \ge 1$, the late-time attractor ($t \to 0^-$) maps universally to expanding power-law inflation $\tilde{a}(\tilde{t}) \propto \tilde{t}^{p_E}$ with $p_E = (\mu - \chi)/(\mu - 1) > 1$ (and exact de~Sitter expansion $\tilde{H} = (1-\chi)M_{\mathrm{Pl}}/\sqrt{\hat{g}}$ at $\mu = 1$). In the early past ($t \to t_*^+$), the dual approaches kination ($w_E = +1$, $\tilde{a} \propto (\Delta\tilde{t})^{1/3}$) whenever $f_2(Z)$ grows at most linearly in $Z$ at large $Z$, which covers the APR model ($f_2 = c_2 - \kappa\sqrt{2Z}$) and arbitrary $d_3$; steeper kinetic asymptotics $f_2(Z) \sim Z^n$ ($n > 1$) yield a softer equation of state $w_E = 1/(2n - 1) < 1$ instead.

We now set $M_{\mathrm{Pl}} = 1$ and compute the exact slow-roll parameters along the full non-attractor solution of the base APR model ($d_3 = -2$, $s = \chi(2-\chi)$). From~\eqref{eq:conformal_map} and~\eqref{eq:y_apr}, the Einstein-frame background variables are
\begin{align}
    \tilde{a}(x) &= \sqrt{\hat{g}}\,e^{\mu\phi(x)}a(x), \qquad
    \mathrm{d}\tilde{t} = \sqrt{\hat{g}}\,e^{\mu\phi}\,\mathrm{d}t, \nonumber\\
    \dot{\phi}_E(x) &\equiv \frac{\mathrm{d}\phi}{\mathrm{d}\tilde{t}} = -\frac{e^{(1-\mu)\phi(x)}}{2\sqrt{\hat{g}}\,x}\left(1 + s x^2\right) > 0, \qquad
    \tilde{H}(x) = \frac{H + \mu\dot{\phi}}{\sqrt{\hat{g}}\,e^{\mu\phi}} = \frac{e^{(1-\mu)\phi(x)}}{2\sqrt{\hat{g}}\,x}\,D(x) > 0,
    \label{eq:app_E_bg}
\end{align}
where we define
\begin{equation}
    D(x) \equiv 2 - \mu\!\left(1 + s x^2\right) < 0 \qquad (x < x_2).
\end{equation}
Note that $D(x)$ never vanishes on the contracting branch $x < x_2 = -1/\chi$, since $1 + s x^2 > 2/\chi > 2/\mu$ for $\chi < 1 \le \mu$.

Using $\mathrm{d}\ln a/\mathrm{d}\phi = 1/(x y) = -2/(1 + s x^2)$, the number of Einstein-frame e-folds $N_E = \ln\tilde{a}$ ($\mathrm{d}N_E = \tilde{H}\,\mathrm{d}\tilde{t}$) satisfies
\begin{equation}
    \frac{\mathrm{d}N_E}{\mathrm{d}\phi} = \mu + \frac{\mathrm{d}\ln a}{\mathrm{d}\phi} = -\frac{D(x)}{1 + s x^2} > 0,
\end{equation}
so the e-fold derivative operator acts purely in terms of $x$:
\begin{equation}
    \frac{\mathrm{d}}{\mathrm{d}N_E} = -\frac{1 + s x^2}{D(x)}\left(\frac{\partial}{\partial\phi} + f_x(x)\frac{\partial}{\partial x}\right), \qquad
    f_x(x) = -\frac{x\!\left[s(2\mu + 1)x^2 + \kappa x + 5 - 2\mu\right]}{1 + s x^2}.
    \label{eq:app_dNE_op}
\end{equation}

Following De~Felice and Tsujikawa~\cite{DeFelice:2011zh}, we evaluate the Horndeski slow-roll parameters with respect to $N_E$. In the Einstein frame, $\tilde{\mathcal{G}}_T = \tilde{\mathcal{F}}_T = 1$, so the tensor slow-roll parameters $\delta_{\mathcal{G}_T} = \delta_{\mathcal{F}_T} = 0$ vanish identically, while the scalar sound speed $u_S$ is conformally invariant and $\tilde{\mathcal{G}}_S = \frac{1}{2}g_S(x)$. The five non-trivial slow-roll parameters are therefore
\begin{equation}
    \epsilon_1 \equiv -\frac{\mathrm{d}\ln\tilde{H}}{\mathrm{d}N_E}, \qquad
    \epsilon_2 \equiv \frac{\mathrm{d}\ln\epsilon_1}{\mathrm{d}N_E}, \qquad
    s_E \equiv \frac{\mathrm{d}\ln u_S}{\mathrm{d}N_E}, \qquad
    \delta_{\mathcal{G}_S} \equiv \frac{\mathrm{d}\ln g_S}{\mathrm{d}N_E}, \qquad
    \delta_\phi \equiv \frac{\mathrm{d}\ln\dot{\phi}_E}{\mathrm{d}N_E}.
    \label{eq:app_DF_defs}
\end{equation}
Applying~\eqref{eq:app_dNE_op} to $\tilde{H}(x)$, $\dot{\phi}_E(x)$, $g_S(x)$, and $u_S^2(x) = P_F(x)/[3(1 + s x^2)]$ from~\eqref{eq:gS_fS_apr}--\eqref{eq:gsfsus_apr} yields exact rational expressions in $x$:
\begin{align}
    \epsilon_1(x) &= \frac{1 + s x^2}{D(x)}\left[1 - \mu - f_x(x)\!\left(\frac{1}{x} + \frac{2\mu s x}{D(x)}\right)\right], \qquad
    \epsilon_2(x) = -\frac{1 + s x^2}{D(x)}\,f_x(x)\,\frac{\epsilon_1'(x)}{\epsilon_1(x)}, \label{eq:app_eps12}\\
    \delta_{\mathcal{G}_S}(x) &= \frac{8 s x^2\,(1 + \chi x)\!\left[(2\mu + 1)(2 - \chi)x + 5 - 2\mu\right]}{(1 + s x^2)(1 - s x^2)\,D(x)}, \label{eq:app_deltaGS}\\
    s_E(x) &= -\frac{1 + s x^2}{2\,D(x)}\,f_x(x)\!\left[\frac{2s(4\mu - 1)x + \kappa}{P_F(x)} - \frac{2 s x}{1 + s x^2}\right], \label{eq:app_sE}\\
    \delta_\phi(x) &= -\frac{1 + s x^2}{D(x)}\left[1 - \mu + f_x(x)\!\left(\frac{2 s x}{1 + s x^2} - \frac{1}{x}\right)\right]. \label{eq:app_deltaphi}
\end{align}

Evaluating~\eqref{eq:app_eps12}--\eqref{eq:app_deltaphi} at the two endpoints of the contracting branch $x \in (-\infty, x_2)$ determines precisely when the Einstein-frame dual is in slow roll:
    \paragraph{Early past:} ($x \to -\infty$, $t \to t_*^+$) Here $f_x(x) \simeq -(2\mu + 1)x$ and $D(x) \simeq -\mu s x^2$, which gives $\epsilon_1 \to 3$, $\delta_\phi \to -3$, and $\epsilon_2, s_E, \delta_{\mathcal{G}_S} \to 0$ identically for all $(\chi, \mu)$. This corresponds to exact stiff-matter kination ($w_E = \frac{2}{3}\epsilon_1 - 1 = +1$); the general solution is never in slow roll near $t_*$.
    \paragraph{Late-time attractor:} ($x \to x_2 = -1/\chi$, $t \to 0^-$) Here $f_x(x_2) = 0$ and $1 + s x_2^2 = 2/\chi$, so $D(x_2) = -2(\mu - \chi)/\chi$, giving
    \begin{equation}
        \epsilon_1(x_2) = \frac{\mu - 1}{\mu - \chi}, \qquad
        \delta_\phi(x_2) = -\frac{\mu - 1}{\mu - \chi}, \qquad
        \epsilon_2(x_2) = s_E(x_2) = \delta_{\mathcal{G}_S}(x_2) = 0.
    \end{equation}
    The Einstein-frame dual is therefore accelerating on the attractor if and only if $\epsilon_1(x_2) < 1$ ($\chi < 1$ for $\mu > 1$), enters strict slow roll ($\epsilon_1, |\delta_\phi| \ll 1$ and $\epsilon_2, s_E, \delta_{\mathcal{G}_S} \to 0$) once the trajectory relaxes to $x_2$ with $(\mu - 1)/(\mu - \chi) \ll 1$, and reduces to exact de~Sitter expansion ($\epsilon_1 = \delta_\phi = 0$) at $\mu = 1$.
Table~\ref{tab:slowroll_limits} summarizes the two asymptotic regimes.

\begin{table}[htbp]
\centering
\caption{Asymptotic values of the De~Felice--Tsujikawa Einstein-frame slow-roll parameters~\eqref{eq:app_DF_defs} for the base APR solution (benchmark values in parentheses are for $\chi = 0.4$, $\mu = 1.0099$).}
\label{tab:slowroll_limits}
\renewcommand{\arraystretch}{1.25}
\begin{tabular}{lll}
\hline\hline
Parameter & Far past ($x \to -\infty$, $t \to t_*^+$: kination) & Attractor ($x \to x_2$, $t \to 0^-$: slow-roll inflation) \\
\hline
$\epsilon_1$ & $3$ & $\dfrac{\mu - 1}{\mu - \chi}$ ($0.0162$) \\
$\epsilon_2$ & $0$ & $0$ \\
$s_E$ & $0$ & $0$ \\
$\delta_{\mathcal{G}_S}$ & $0$ & $0$ \\
$\delta_\phi$ & $-3$ & $-\dfrac{\mu - 1}{\mu - \chi}$ ($-0.0162$) \\
\hline\hline
\end{tabular}
\end{table}

\begin{figure}[htbp]
    \centering
    \includegraphics[width=0.96\textwidth]{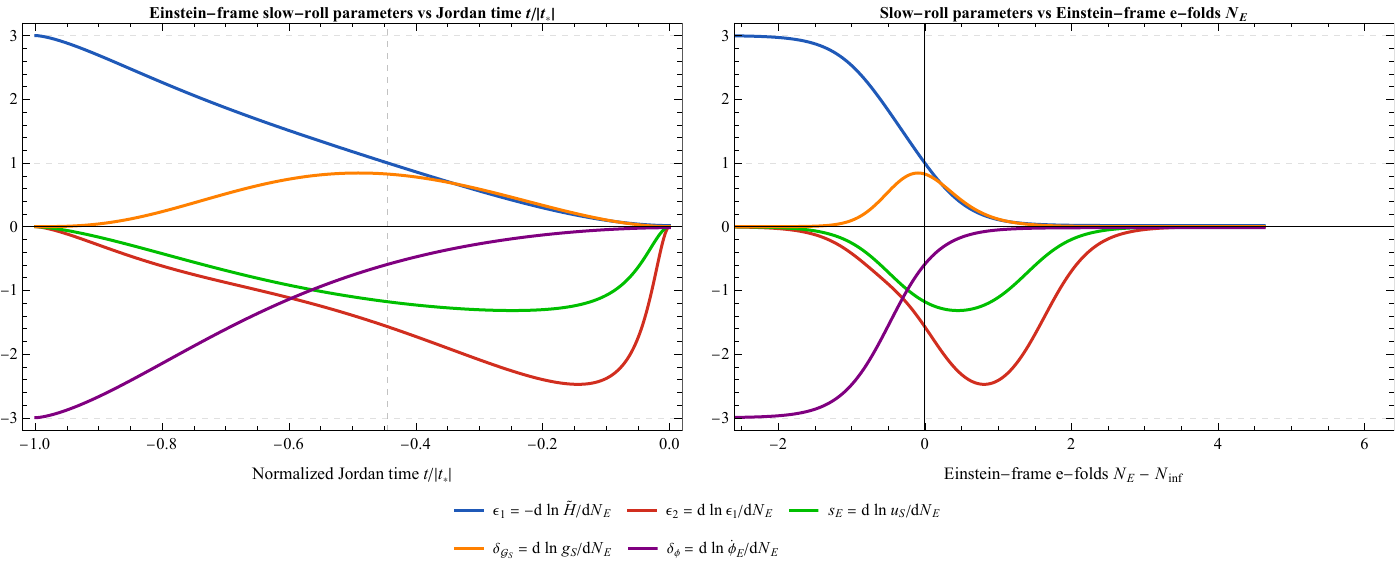}
    \caption{Evolution of the five De~Felice--Tsujikawa Einstein-frame slow-roll parameters~\eqref{eq:app_DF_defs} for the benchmark APR model ($\chi = 0.4$, $\mu = 1.0099$) versus normalized Jordan time $t/|t_*|$ (\emph{left}) and Einstein-frame e-folds $N_E - N_{\mathrm{inf}}$ (\emph{right}), where $N_{\mathrm{inf}}$ marks the onset of acceleration $\epsilon_1 = 1$ ($t_{\mathrm{inf}}/|t_*| = -0.444$, vertical dashed line). During the kination-to-inflation transition, $\epsilon_2$ and $s_E$ reach $\mathcal{O}(1)$ ($\min\epsilon_2 \approx -2.5$, $\min s_E \approx -1.3$ near $N_E - N_{\mathrm{inf}} \approx 0.8$), before all five parameters relax below $0.05$ within $\Delta N_E \approx 3$ e-folds.}
    \label{fig:slow_roll_params}
\end{figure}

During the intermediate transition, slow roll does not hold even after acceleration starts. For the benchmark $(\chi = 0.4, \mu = 1.0099)$, $\epsilon_1(x)$ decreases monotonically from $3$ and crosses the acceleration threshold $\epsilon_1 = 1$ at $x_{\mathrm{inf}} = -3.420$ ($t_{\mathrm{inf}}/|t_*| = -0.444$, where $u_S^2 = 0.201$). At that point, the remaining slow-roll parameters are still of order unity: $\epsilon_2 \approx -1.57$, $s_E \approx -1.18$, and $\delta_{\mathcal{G}_S} \approx +0.83$. Within $\Delta N_E \approx 3.0$ Einstein-frame e-folds after $\epsilon_1 = 1$, however, all five parameters drop below $0.05$ and remain in slow-roll inflation for all $N_E \to +\infty$ as $t \to 0^-$ (see Fig.~\ref{fig:slow_roll_params}). Figure~\ref{fig:jordan_vs_einstein} illustrates this smooth transition from kination ($w_E = +1$) to quasi-de~Sitter inflation ($w_E \approx -0.99$).

\bibliographystyle{JHEP}
\bibliography{references}{}

\end{document}